%% file: main_arxiv.tex
\documentclass[compsoc,conference,a4paper,10pt,times]{IEEEtran}
\IEEEoverridecommandlockouts
\usepackage{array}
\usepackage[nocompress]{cite}
\usepackage{amsmath,amssymb}
\usepackage{graphicx,booktabs,subcaption,xcolor}
\usepackage{url}
\usepackage{algorithm}
\usepackage{algpseudocode}
\usepackage{bm}
\usepackage{listings}

\usepackage{fontawesome5}
\definecolor{codegreen}{RGB}{0,128,0}

\usepackage{tikz}
\definecolor{maskfill}{RGB}{255,228,228}
\definecolor{maskline}{RGB}{170,0,0}
\DeclareRobustCommand{\mask}{%
  \tikz[baseline=(m.base)]{\node[draw=maskline, fill=maskfill,
    text=maskline, rounded corners=1pt, inner xsep=2pt, inner ysep=1pt,
    font=\ttfamily\footnotesize] (m) {MASK};}}

\usepackage[hidelinks]{hyperref}

\newtheorem{definition}{Definition}
\newtheorem{lemma}{Lemma}
\newtheorem{theorem}{Theorem}
\newtheorem{proposition}{Proposition}

\newcommand{\eps}{\varepsilon}
\newcommand{\Dal}{D_\alpha}
\newcommand{\Lw}{\mathcal{L}}

\newcommand{\method}{\textsc{DP-Diffuse}}

\begin{document}

\title{\method{}: Differentially Private Inference\\ for Masked Diffusion Language Models}

\author{%
  \IEEEauthorblockN{Rushil Thareja\IEEEauthorrefmark{1},
                    Yulian Wu\IEEEauthorrefmark{2},
                    Praneeth Vepakomma\IEEEauthorrefmark{1}\IEEEauthorrefmark{3},
                    Nils Lukas\IEEEauthorrefmark{1}}
  \IEEEauthorblockA{\IEEEauthorrefmark{1}Mohamed bin Zayed University of Artificial Intelligence, Abu Dhabi, UAE\\
                    \{rushil.thareja, praneeth.vepakomma, nils.lukas\}@mbzuai.ac.ae}
  \IEEEauthorblockA{\IEEEauthorrefmark{2}National University of Singapore, Singapore\\
                    yulian.wu@nus.edu.sg}
  \IEEEauthorblockA{\IEEEauthorrefmark{3}Massachusetts Institute of Technology, Cambridge, MA, USA}
  \IEEEauthorblockA{\href{https://github.com/rushil-thareja/dp-diffuse-official}{%
    \textcolor{codegreen}{\faGithub\ \texttt{github.com/rushil-thareja/dp-diffuse-official}}}}}

\maketitle

\begin{abstract}
Sensitive text is increasingly processed by external models and services. The
common safeguard, removing Personally Identifiable Information (PII), leaves
surrounding tokens that can still reveal what was removed, and removing more
of them destroys utility. Paraphrasing with a local language model preserves
utility but gives no control over how much private information reaches the
output. Differentially private inference (DPI) provides this control: the
sensitivity of the paraphrase to the private input is bounded by a budget
$\eps$ that the data owner sets. Its cost is compute and latency, since a
model must generate every document and autoregressive models emit one token
per forward pass. Masked diffusion language models such as \texttt{LLaDA} and
\texttt{Dream} commit multiple tokens per pass, but DPI has not been developed
for them. We introduce \method{}, which makes both decisions of each denoising
step differentially private and composes them into one document-level
guarantee: each token is sampled from a mixture of public and private
predictions with bounded R\'enyi divergence from the public prediction, and
the positions to commit are selected by an exponential mechanism anchored to
the public model's confidence. Because diffusion models denoise a canvas step
by step from placeholder tokens into text, an adversary may observe the
intermediate canvases, so our guarantee covers the release of this entire
trajectory. Inference attacks on the PII that observe the final text, an
intermediate canvas, or the full trajectory remain near chance at budgets that
yield useful text, and at matched budgets \method{} achieves a five times
lower negative ELBO than adapted baselines.
\end{abstract}

\begin{IEEEkeywords}
differential privacy, diffusion language models, private inference
\end{IEEEkeywords}

\IEEEpeerreviewmaketitle

\section{Introduction}
\label{sec:intro}

Sensitive text routinely leaves the environment in which it was created.
Consider a law firm that must answer a question about an ongoing litigation
using 100 pertinent documents, among them contracts, medical records, and
witness testimonies. The language models most capable of this reasoning are
hosted by third parties, yet the documents are confidential. They describe
individuals, such as a victim or a witness, who differ in the protection they
require. The firm must therefore release a version of each document that
remains useful for the query, while bounding how much that version reveals
about any one of these individuals.

\begin{figure}[!t]
\centering
\includegraphics[width=\columnwidth]{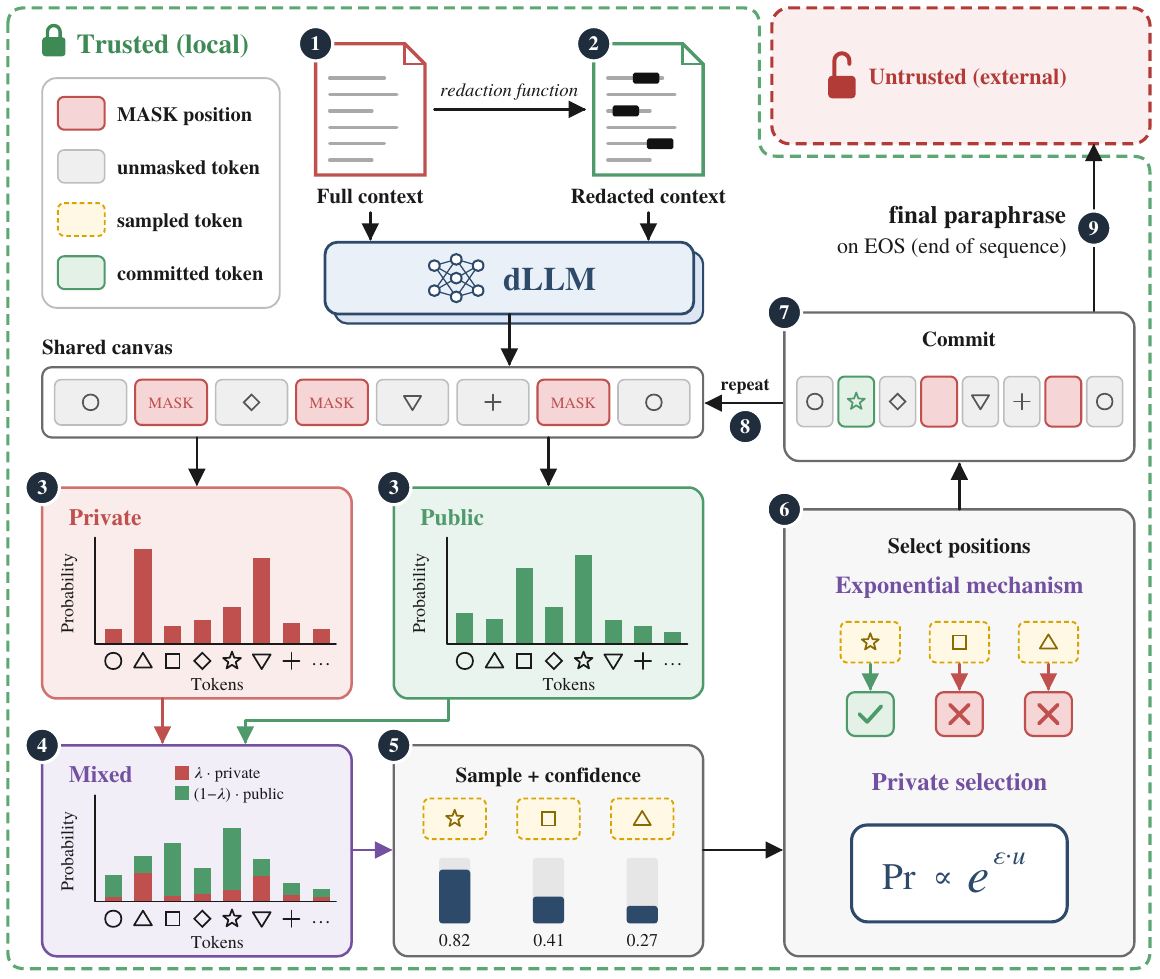}
\caption{\method{}: The full (1) and redacted (2) contexts form the private
and public inputs, and the same dLLM is run on both to predict the masked
positions of a shared canvas. This gives private and public token
distributions (3), which are mixed within R\'enyi divergence $\alpha\beta$ to the
public (4). A candidate token is sampled at each masked position and scored
by its confidence (5). An exponential mechanism privately selects $k$ positions
(6), which are committed (7), and the process repeats (8). The final
paraphrase is released externally (9); the guarantee still covers
every intermediate canvas.}
\label{fig:overview}
\end{figure}

The common practice is to redact sensitive information locally, most often
PII such as names and addresses~\cite{PII_EXP_1,PII_EXP_2}. Redaction offers no formal guarantee and has
several limitations. The remaining tokens are released verbatim, so wording
and style are preserved; in the example above, the style of a testimony can
identify the witness who wrote it. The remaining text also carries quasi-identifiers such as dates
and locations, which large language models (LLMs) link with background
knowledge to infer the redacted PII~\cite{staab2024beyond}. Redacting the
quasi-identifiers as well damages the utility of the document~\cite{lukas2023analyzing},
and the redaction itself is evident: the gaps show a reader where information
was withheld.

A better alternative is to paraphrase each document with a local language
model~\cite{staab2025large,frikha-etal-2025-incognitext}. The document is passed to the model together
with a paraphrasing prompt, and the model generates a new version that is
released in place of the original. The new version alters wording and style,
which protects the author's identity~\cite{utpala2023locally}, and it
empirically resists attacks that recover the PII.
Paraphrasing is also a lower-capacity task, and existing work shows that small models, even those with fewer
than 1B parameters, perform it well~\cite{jung2024impossibledistillationlowqualitymodel}.  Without a formal privacy mechanism, however, the data owner has no control over how much
private information reaches the paraphrase. Thareja et
al.~\cite{thareja2026dpfusion} show that membership inference attacks ~\cite{shi2024detecting,yeom2018privacy} on the
PII of the input document reach success rates above 60\% against such
paraphrases.

Differentially private inference
(DPI)~\cite{thareja2026dpfusion,flemings2024adaptively} addresses this
limitation: it formally bounds how much private information leaks into the
released paraphrase by a budget $\eps$, which the data owner sets at
inference time. Existing DP approaches
either randomize the input, replacing sensitive tokens before
inference~\cite{yue2021santext,chen2023custext,tong2023inferdpt}, or privatize
inference itself: they add noise to the model's output
distribution~\cite{majmudar2022differentially,utpala2023locally}, sample from
clipped masked-language-model predictions~\cite{meisenbacher2024dpmlm}, or
blend the model's predictions with and without the sensitive context under a
divergence bound~\cite{thareja2026dpfusion}. These inference-time mechanisms are designed for autoregressive decoding, in
which the model emits one token per forward pass~\cite{brown2020language};
even DPI for masked language models~\cite{meisenbacher2024dpmlm}, which
builds on encoder-only models such as \texttt{BERT}~\cite{BERT}, replaces the tokens of
the input one position at a time.

Practical local deployment of DPI is bottlenecked by the token-by-token
inference of autoregressive LLMs. Diffusion language models (dLLMs) model
language differently: starting from a fully masked sequence, they iteratively
denoise multiple positions in parallel, with bidirectional attention over the
partially generated text~\cite{austin2021structured,sahoo2024simple}. Two
recent dLLMs, \texttt{LLaDA}~\cite{nie2025large} and
\texttt{Dream}~\cite{ye2025dream}, perform comparably to autoregressive LLMs
of the same size. dLLMs also follow scaling laws similar to those of
autoregressive models, with capability growing at a comparable rate in model
size and compute~\cite{nie2025scaling}, and recent improvements in decoding
raise their throughput in tokens per second~\cite{khanna2025mercury,song2025seed,wu2025fastdllm}. dLLMs are therefore well suited for local DPI, yet DPI has been developed
only for autoregressive LLMs. The only prior work beyond them targets masked
language models such as
\texttt{BERT}~\cite{meisenbacher2024dpmlm,majmudar2022differentially}, which
are not generative: they fill in masked tokens of an existing text and cannot
produce a document from an empty sequence conditioned on a paraphrasing prompt.

dLLMs generate text on a
\emph{canvas}, a fully masked sequence that is denoised over many steps. Each
step makes two decisions: it samples a token for every masked position, and
it commits the positions in which the model is most
confident~\cite{nie2025large,ye2025dream}. Beyond the sampled tokens, the
choice of positions is itself computed from token distributions that are a
function of the private document. An adversary who observes the intermediate
canvases can therefore learn about the private tokens from the order in which
positions are committed. In most use cases only the final text is released,
but cases can be envisioned in which the intermediate canvases are exposed,
for instance when an interface displays the text as it is denoised. Our guarantee therefore covers both decisions, each under its own budget, so
that the data owner decides how much protection each receives. For instance,
a data owner who releases only the final text can leave position selection
effectively unprotected by assigning it a large budget ($\eps$).

We introduce \method{}, the first DPI mechanism for dLLMs
(Figure~\ref{fig:overview}). At each denoising step, \method{} (1) samples
every token from a mixture of the model's predictions with and without the
private document, calibrated so that its R\'enyi divergence from the public
prediction stays within a bound, following
DP-Fusion~\cite{thareja2026dpfusion}, and (2) selects the positions to commit
with an exponential mechanism~\cite{mcsherry2007mechanism} whose base measure
is the public model's confidence. We prove that the two decisions compose across all denoising steps into one
document-level guarantee that covers every intermediate canvas and allows
granular control of the privacy budget for each decision.

We evaluate \method{} on two different dLLMs, \texttt{LLaDA} and \texttt{Dream}, across
three domains: legal~\cite{tab}, clinical~\cite{maccrobat2020}, and
financial~\cite{li2025papillon}. We measure utility
with an LLM judge that compares each paraphrase against generation from the redacted document,
and with 2 quantitative metrics: (1) perplexity~\cite{perplexity} under
\texttt{Qwen2.5-7B}, and (2) the per-token evidence
lower bound (ELBO) of the paraphrase given the source document under the
generating diffusion model~\cite{sahoo2024simple}.
For privacy, beyond the theoretical guarantee $\eps$, we measure empirical
privacy with three inference attacks: on the final paraphrase, on an
intermediate canvas, and on the full trajectory of canvases, which is the
most capable adversary.

\section{Background}
\label{sec:background}

\subsection{Masked Diffusion Language Models}
\label{sec:bg-dllm}

Let $\mathcal{V}$ be the vocabulary and $\mask$ the special mask token, which
serves as a placeholder. Given a context (the prompt), a masked diffusion language model generates a
response of length $L$ on a \emph{canvas}
$x \in (\mathcal{V} \cup \{\mask\})^L$. Generation starts from a fully masked
canvas $x_0 = (\mask, \dots, \mask)$ and, over $T$ steps, progressively
replaces masks with tokens until $x_T \in \mathcal{V}^L$. Once committed, a
token is not changed again.

At step $t$, a single forward pass on the current canvas produces a matrix of
logits
\begin{equation}
  Z_t = f_\theta(\mathrm{context}, x_{t-1}) \in \mathbb{R}^{L \times |\mathcal{V}|}.
  \label{eq:logits}
\end{equation}
Let $M_t = \{\, i : x_{t-1,i} = \mask \,\}$ be the set of masked positions. For
each $i \in M_t$, the model defines a categorical distribution over the
vocabulary,
\begin{equation}
  p_{t,i}(v) = \mathrm{softmax}(Z_{t,i})_v, \qquad v \in \mathcal{V}.
  \label{eq:percat}
\end{equation}
Because attention is bidirectional, each $p_{t,i}$ conditions on the context
and on all tokens committed so far, on both sides of position $i$, and the
predictions for all masked positions come from the same forward pass.

Each step makes two decisions:
\begin{enumerate}
  \item \textbf{Position selection:} Choose a set $S_t \subseteq E_t$ of $k$
  positions to commit, where $E_t \subseteq M_t$ is the set of eligible
  positions: all masked positions, or only those in the current block under
  semi-autoregressive block decoding~\cite{nie2025large}.
  \item \textbf{Token selection:} For each $i \in S_t$, draw a token
  $y_i \sim p_{t,i}$.
\end{enumerate}
The canvas is then updated as:
\begin{equation}
  x_{t,i} =
  \begin{cases}
    y_i, & i \in S_t,\\
    x_{t-1,i}, & \text{otherwise}.
  \end{cases}
  \label{eq:update}
\end{equation}
Recent dLLMs choose $S_t$ by the model's own
confidence~\cite{nie2025large,ye2025dream}: the sampler drafts a candidate
token at every masked position and commits the $k$ candidates with the
highest predicted probability, while the remaining positions stay masked. The vocabulary contains an end-of-sequence token
$\langle\text{EOS}\rangle \in \mathcal{V}$. Positions after the first
committed $\langle\text{EOS}\rangle$ are not eligible and are discarded
from the output, and decoding stops once every position before it is
committed.

Committing $k$ tokens per step gives $T = L/k$ steps. This parallel
commitment is why a dLLM can reach a higher throughput, in tokens per second,
than an autoregressive LLM of the same size: the forward pass is the
expensive operation, and each pass yields $k$ tokens instead of one (Appendix \ref{sec:ar}).

\subsection{Private Inference}
\label{sec:bg-private-inference}

Paraphrasing with a local language model is an important way to create
privacy-preserving versions of local
data~\cite{mattern2022limits,staab2025large}. A plain paraphrase, however,
still leaks the private input \cite{thareja2026dpfusion}, offers no formal guarantee, and gives the
data owner no control over how much private information it
discloses. Differentially private inference (DPI)
addresses these issues. It randomizes the sampling of the output tokens so that their sensitivity to
the private input is bounded. We now define differential
privacy formally.

\textbf{Differential privacy.}
A randomized mechanism $\mathsf{M}$ satisfies $(\eps,\delta)$-differential
privacy (DP)~\cite{dwork2006calibrating,dwork2014algorithmic} if, for all
adjacent inputs $D \simeq D'$ and all sets of outputs $O$,
\begin{equation}
  \Pr[\mathsf{M}(D) \in O] \le e^{\eps}\,\Pr[\mathsf{M}(D') \in O] + \delta.
  \label{eq:dp}
\end{equation}
Smaller $\eps$ and $\delta$ mean stronger privacy. We track privacy with
R\'enyi DP (RDP)~\cite{mironov2017renyi}, which composes additively over
repeated use of a mechanism.

\begin{definition}[R\'enyi DP]
For $\alpha > 1$, the R\'enyi divergence between distributions $P$ and $Q$ is
$\Dal(P\,\|\,Q) = \frac{1}{\alpha-1}\log \mathbb{E}_{x\sim Q}\big[(P(x)/Q(x))^{\alpha}\big]$.
A mechanism $\mathsf{M}$ satisfies $(\alpha,\rho)$-RDP if
$\Dal(\mathsf{M}(D)\,\|\,\mathsf{M}(D')) \le \rho$ for all adjacent
$D \simeq D'$.
\end{definition}

\noindent If mechanisms satisfying $(\alpha,\rho_1),\dots,(\alpha,\rho_n)$-RDP
are applied in sequence, even adaptively, the composition satisfies
$(\alpha, \sum_j \rho_j)$-RDP. An RDP bound converts to $(\eps,\delta)$-DP for
any $\delta > 0$ via~\cite{balle2020hypothesis}:
\begin{equation}
  \eps = \rho + \log\frac{\alpha-1}{\alpha} - \frac{\log\delta + \log\alpha}{\alpha-1}.
  \label{eq:rdp-conversion}
\end{equation}
Differentially private inference (DPI) applies this bound to inference: the
mechanism $M$ is the model generating an output from its input, and the
guarantee holds with respect to that input. $M$ provides
$(\alpha,\rho)$-DPI if, for every document $D$,
\begin{equation}
  D^{\leftrightarrow}_{\alpha}\bigl(M(D) \,\|\, M(D_{\mathrm{pub}})\bigr)
  \le \rho,
  \label{eq:dpi}
\end{equation}
where $D_{\mathrm{pub}} \leftarrow \textsc{Scrub}(D)$ is the redaction of
$D$. Each document thus has a single neighbor, its redaction
$D_{\mathrm{pub}}$, which is an instance of Blowfish
privacy~\cite{He_2014}. This neighborhood links the guarantee to the threat
model and the security game defined in this work.

An autoregressive (AR) model samples each token from
$p(y \mid c, x_{<j}) = \mathrm{softmax}(z_j/\tau)_y$, where $c$ is the context,
$x_{<j}$ the tokens generated so far, $z_j \in \mathbb{R}^{|\mathcal{V}|}$ the
logits, and $\tau$ the temperature. Existing DPI mechanisms privatize this
per-token distribution, and composing over the generated tokens yields a
document-level guarantee.

\textbf{DP-Fusion}~\cite{thareja2026dpfusion} queries the model twice: once on a
\emph{public} context in which sensitive tokens are removed, giving
$p^{\text{pub}}$, and once on the full \emph{private} context, giving
$p^{\text{priv}}$. It samples from the convex mixture:
\begin{equation}
  q = (1-\lambda)\,p^{\text{pub}} + \lambda\,p^{\text{priv}},
  \label{eq:fusion-mix}
\end{equation}
where $\lambda \in [0,1]$ is the largest value for which
$D^{\leftrightarrow}_{\alpha}\big(q \,\|\, p^{\text{pub}}\big)
= \max\{\Dal(q \,\|\, p^{\text{pub}}),\, \Dal(p^{\text{pub}} \,\|\, q)\}
\le \alpha\beta$ at a fixed order $\alpha$. Each token therefore costs at most $\alpha\beta$ in order-$\alpha$
RDP, and $\lambda$ adapts per token: when the private context changes the
prediction little, more of $p^{\text{priv}}$ passes through at the same cost. The guarantee is local, since the data owner applies the mechanism before
release. It is the DPI guarantee of Eq.~\eqref{eq:dpi}, stated for each group of
sensitive tokens separately: the neighbor of a document is the version in
which that group is redacted. When all sensitive tokens form a single group,
this reduces to the redaction neighborhood of our definition.
We use this single-group case. The private context and its public counterpart
form the only adjacent pair, so the guarantee covers all sensitive tokens
jointly. This choice has two reasons: the number of forward passes per step
no longer grows with the number of groups, such as names and dates, and one
budget moves the output smoothly between the public and the private setting.

\subsection{DPI for Masked Language Models}
\label{sec:dpi_mlm}
We now present existing methods that achieve DPI in the sense of
Eq.~\eqref{eq:dpi}. Beyond autoregressive LLMs, DPI has also been studied for
masked language models (MLMs) such as \texttt{BERT} and \texttt{RoBERTa}, a
different class of model from dLLMs.

\textbf{DP-Decoding}~\cite{majmudar2022differentially}, evaluated on a masked
encoder, mixes the predictive distribution $p_{t,i}$ of
Eq.~\eqref{eq:percat} with the uniform distribution over $\mathcal{V}$,
\begin{equation}
  q(v) = \lambda\, p(v) + \frac{1-\lambda}{|\mathcal{V}|},
  \qquad
  \eps_{\text{tok}} = \log\frac{1 + (|\mathcal{V}|-1)\lambda}{1-\lambda},
  \label{eq:bg-dpdecoding}
\end{equation}
so every token keeps a probability floor; the resulting bound targets training
data but also protects the inference input.

\textbf{DP-MLM}~\cite{meisenbacher2024dpmlm}, rewrites a document with RoBERTa,
one position at a time, using the token rule of
DP-Prompt~\cite{utpala2023locally}: it clips the logits $z$ to
$[b_{\text{lo}}, b_{\text{hi}}]$ and samples with the exponential
mechanism~\cite{mcsherry2007mechanism},
\begin{equation}
  q(v) \propto \exp\!\Big(\frac{\eps_{\text{tok}}\,\bar{z}(v)}{2(b_{\text{hi}} - b_{\text{lo}})}\Big),
  \label{eq:bg-dpmlm}
\end{equation}
where $\bar{z}$ are the clipped logits, giving $\eps_{\text{tok}}$-DP per
token.

These methods
differ from dLLM inference three aspects: (i) \emph{Model:} MLMs are
comparatively small encoders trained to fill in individual masked tokens,
whereas dLLMs are large, instruction-following generative models.
(ii) \emph{Generation:} MLM-based rewriting edits an existing text in place,
one position at a time, so the output inherits the length and structure of
the input. A dLLM generates new text from a fully masked canvas, committing
several tokens per step over many iterations. (iii) \emph{Decisions:} in MLM
rewriting, the order of positions is fixed in advance, so only the token
choice is privatized. In a dLLM, the sampler also chooses which positions to
reveal, based on the model's confidence, and this decision depends on the
private input.

\textit{To our knowledge, no existing DPI mechanism addresses dLLM inference.} For evaluation, we therefore adapt the token rules of
DP-Decoding and DP-MLM to our setting, running them on the same dLLM and
decoding loop as \method{} with a fixed, data-independent position order
(Section~\ref{sec:setup}).

\section{Threat Model}
\label{sec:threat}

\begin{figure}[t]
  \centering
  \includegraphics[width=\columnwidth]{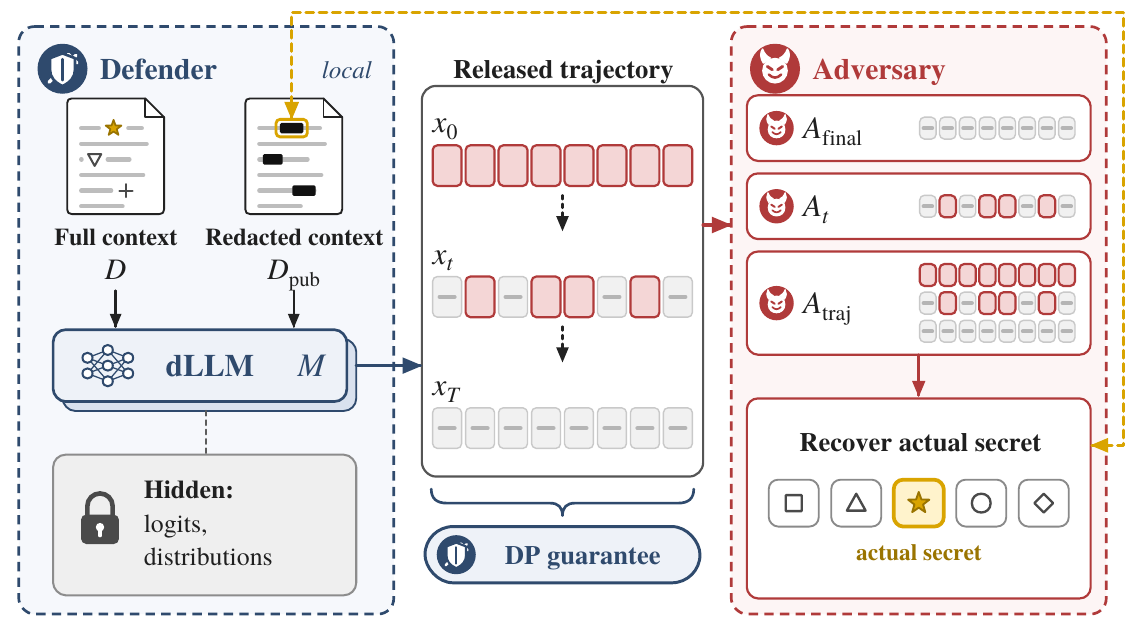}
  \caption{\textbf{Threat model.} The defender locally runs the mechanism
  $\mathsf{M}$ on a dLLM with its private document $D$ and public version
  $D_{\text{pub}}$, keeping logits and token distributions hidden, and releases
  only the trajectory $x_0 \rightarrow \dots \rightarrow x_T$.
  Adversaries $\mathcal{A}_{\text{final}}$, $\mathcal{A}_{t}$, and
  $\mathcal{A}_{\text{traj}}$ observe the final paraphrase, an intermediate
  canvas, or the full trajectory, respectively, and try to recover the
  sensitive value $s$ from a candidate set $C$. Our theoretical privacy guarantee covers the full trajectory and therefore bounds
  all three.}
  \label{fig:threat}
\end{figure}

\method{} is a DPI mechanism (Section~\ref{sec:bg-private-inference}) for local text sanitization: a data owner who holds sensitive text, such as
records containing PII, sanitizes it on premises before sharing it with an
untrusted party. We use documents as the running example. Instead of releasing
a document directly, the data owner paraphrases it locally with \method{}
running on a dLLM and releases only the paraphrase.
Figure~\ref{fig:threat} illustrates the threat model.

\textbf{Defender.}
The defender holds a private document $D$ and an open-weight dLLM with
parameters $\theta$, which it runs locally. It knows exactly which tokens of
$D$ are sensitive and removes them to obtain the public version
$D_{\text{pub}} \leftarrow \textsc{Scrub}(D)$. Its goal is to release a
paraphrase of $D$ that remains useful, while bounding what the paraphrase
reveals about the sensitive tokens. To this end, the defender runs the
mechanism $\mathsf{M}$ on the private input $D$ and the public input
$D_{\text{pub}}$, generating the paraphrase over $T$ denoising steps. This
produces a trajectory of canvases:
$$
  x_0 \rightarrow x_1 \rightarrow \dots \rightarrow x_T,
$$
where $x_0$ is fully masked, each intermediate canvas $x_t$ contains the
tokens committed up to step $t$ with the remaining positions still masked,
and $x_T$ is the final paraphrase. In autoregressive generation, an
intermediate output is a prefix of the final text. In dLLM decoding, an
intermediate canvas $x_t$ contains tokens at arbitrary positions and reveals
which positions were committed first. In some deployments these canvases are
released, for instance through an interface that displays the text as it is
denoised. For auditing, we model the most capable adversary: one who observes the full
trajectory sees everything that an adversary of the final paraphrase sees.
Our analysis covers the release of every intermediate canvas as well as the
final paraphrase, which establishes an upper bound on what any weaker
adversary can learn.

\textbf{Adversary.}
The adversary aims to recover the sensitive tokens of $D$. It knows the dLLM,
its weights $\theta$, and the public document $D_{\text{pub}}$, which
contains everything in $D$ except the sensitive tokens. The inference process
is controlled by the defender: the adversary has no access to the logits, token distributions, or
unselected candidates. We model this most capable adversary for auditing, and distinguish three
variants by what they observe of the generation:
\begin{itemize}
  \item $\mathcal{A}_{\text{final}}$ observes the final paraphrase $x_T$;
  \item $\mathcal{A}_{t}$ observes an intermediate canvas $x_t$ for some
  step $t < T$;
  \item $\mathcal{A}_{\text{traj}}$ observes the full trajectory
  $(x_1, \dots, x_T)$, including the order in which positions are revealed.
\end{itemize}
$\mathcal{A}_{\text{traj}}$ is the strongest of the three: both other views can
be computed from its observation. Our privacy guarantee covers the full trajectory and therefore bounds all
three adversaries.

\textbf{Security game.}
The sensitive tokens of $D$ are divided into groups $g \in \mathcal{G}$. A
group collects tokens of one kind, such as names or dates, or tokens from one
source, such as the records of one patient among several whose data share a
context. The adversary targets one group at a time. A document contains many
sensitive entities, each spanning several tokens, and an attack on all of
them at once would understate the success of an adversary who proceeds group
by group, for example recovering the patient names first and the dates next.
For a target group $g$, the secret $s_g$ is the assignment of values to all
sensitive tokens of $g$ in $D$; the groups and their values are taken from
the annotations of the datasets we use. The challenger gives the adversary a
\emph{candidate set} $C_g$, which contains the true assignment $s_g$ and
$|C_g| - 1$ decoys. Each decoy is sampled uniformly at random from the
entities of group $g$ in other documents of the same annotated dataset, so
that the decoys and $s_g$ follow the same distribution. The adversary must
identify $s_g$ in $C_g$ from one of three views $V$ of the trajectory
$\tau = (x_1, \dots, x_T)$:
\begin{equation}
  V_{\text{final}} = x_T,
  \qquad
  V_t = x_t \;\; (t < T),
  \qquad
  V_{\text{traj}} = \tau.
  \label{eq:views}
\end{equation}
For a view $V \in \{V_{\text{final}}, V_t, V_{\text{traj}}\}$, the game is {\boldmath$\mathsf{Recover}^{\mathsf{M}}_{\mathcal{A}, V}$}:
\begin{enumerate}
  \item The challenger samples a document $D \sim \mathcal{D}$, selects a
  target type $g$, and forms $D_{\text{pub}}$.
  \item The challenger runs $\mathsf{M}(D, D_{\text{pub}})$ and obtains the
  trajectory $\tau$.
  \item The challenger gives the adversary the view $V$ and the candidate set
  $C_g$.
  \item The adversary outputs a guess
  $\hat{s} \leftarrow \mathcal{A}(V, D_{\text{pub}}, C_g, \theta, \mathsf{M})$.
  \item $\mathcal{A}$ \emph{wins} if $\hat{s} = s_g$.
\end{enumerate}

\noindent The attack success rate and the advantage over random guessing are
\begin{equation}
  \begin{aligned}
    \mathrm{ASR}_V(\mathcal{A}) &= \Pr[\mathcal{A} \text{ wins}],\\
    \mathrm{Adv}_V(\mathcal{A}) &= \mathrm{ASR}_V(\mathcal{A}) - \frac{1}{|C_g|},
  \end{aligned}
  \label{eq:asr}
\end{equation}
over the randomness of the document, the mechanism, and the adversary.

\section{Conceptual Approach}
\subsection{The \method{} Mechanism}
\label{sec:mechanism}

\begin{algorithm}[t]
\footnotesize
\caption{\method{}: differentially private decoding for masked diffusion
language models.}
\label{alg:dp-diffuse}
\begin{algorithmic}[1]
\Require model $f_\theta$; private, public contexts $c(D)$, $c(D_{\text{pub}})$;
canvas length $L$; commit size $k$; block size $B$, current block $\mathcal{B}_t$;
R\'enyi $\alpha$; token budget $\beta$; selection $\eta$;
public weight $\kappa$; sensitivity $\Delta_U$
\Function{\method{}}{$f_\theta, D, D_{\text{pub}}$}
  \State $x_0 \gets (\mask, \dots, \mask) \in (\mathcal{V} \cup \{\mask\})^L$
  \For{$t = 1, \dots, L/k$}
    \State $e_t \gets \textsc{FirstEOS}(x_{t-1})$
    \Comment{first $\langle\text{EOS}\rangle$; $L{+}1$ if none}
    \Statex \hspace{2.6em}where $\textsc{FirstEOS}(x) = \min\big(\{ i : x_{i} = \langle\text{EOS}\rangle \} \cup \{L+1\}\big)$
    \State $E_t \gets \{ i \in \mathcal{B}_t : x_{t-1,i} = \mask,\ i < e_t \}$
    \Comment{masked}
    \State $p^{\text{pub}}_{t} \gets \mathrm{softmax}\big(f_\theta(c(D_{\text{pub}}), x_{t-1})\big)$
    \Comment{public prediction}
    \State $p^{\text{priv}}_{t} \gets \mathrm{softmax}\big(f_\theta(c(D), x_{t-1})\big)$
    \Comment{private prediction}
    \For{each $i \in E_t$}
      \State $\lambda_{t,i} \gets \max\big\{\lambda \in [0,1] :
             \max\{\Dal(q^{(\lambda)}_{t,i} \| p^{\text{pub}}_{t,i}),$
      \Statex \hspace{8.6em}$\Dal(p^{\text{pub}}_{t,i} \| q^{(\lambda)}_{t,i})\} \le \alpha\beta\big\}$
      \State $y_{t,i} \sim q_{t,i} = (1-\lambda_{t,i})\,p^{\text{pub}}_{t,i} + \lambda_{t,i}\,p^{\text{priv}}_{t,i}$
      \Comment{draft token}
      \State $a_{t,i} \gets p^{\text{pub}}_{t,i}(y_{t,i})$
      \Comment{public confidence in draft token}
      \State $s_{t,i} \gets q_{t,i}(y_{t,i})$
      \Comment{mixed dist. confidence in token}
    \EndFor
    \State $k_t \gets \min(k, |E_t|)$
    \Comment{for $S \subseteq E_t$, $|S| = k_t$}
    \State $A(S) \gets \tfrac{1}{k_t}\sum_{i \in S} a_{t,i},\;
            U(S) \gets \tfrac{1}{k_t}\sum_{i \in S} s_{t,i}$
    \State $S_t \sim \Pr[S] \propto \exp\!\big(\kappa A(S) + \tfrac{\eta}{2\Delta_U} U(S)\big)$
    \Comment{one draw}
    \State $x_{t,i} \gets y_{t,i}$ for $i \in S_t$;\; $x_{t,i} \gets x_{t-1,i}$ otherwise\ \Comment{commit}
    \If{$x_{t,i} \neq \mask$ for all $i < \textsc{FirstEOS}(x_t)$}
      \State \textbf{break}\Comment{output complete}
    \EndIf
  \EndFor
  \State \Return $(x_1, \dots, x_t)$
\EndFunction
\end{algorithmic}
\end{algorithm}

We introduce \method{}, the first DPI mechanism for masked diffusion language
models (dLLMs). A dLLM generates text over $T$ steps: at step $t$, it drafts
a token at every masked position of the canvas $x_{t-1}$, selects the
positions to commit, and commits them to obtain $x_t$, which yields the
trajectory $(x_1, \dots, x_T)$. Both decisions depend on the private context.
\method{} provides differential privacy for both, so each intermediate canvas
$x_t$, and therefore the full trajectory, can be released. \emph{Tokens} are sampled from a convex mixture of the public and private
predictions under a bounded R\'enyi divergence, following
DP-Fusion~\cite{thareja2026dpfusion}, whose mixture, in turn based on the
approach of Flemings et al.~\cite{flemings-etal-2024-differentially}, achieves a better
privacy--utility trade-off than comparable DPI methods. \emph{Positions} are selected with an
exponential mechanism~\cite{mcsherry2007mechanism} scored by the confidence
of the drafted tokens. Confidence is the standard signal by which dLLM
samplers choose positions and adapt the decoding
schedule~\cite{nie2025large,ye2025dream,mohamed2025sched}; \method{} retains
this signal and makes the selection itself differentially private.

\textbf{Public and private predictions.}
The defender wraps the document $D$ and its public version $D_{\text{pub}}$
(Section~\ref{sec:threat}) in the same paraphrasing instruction, which gives a
private context $c(D)$ and a public context $c(D_{\text{pub}})$. At step $t$, the model is run on the current canvas $x_{t-1}$ under both
contexts (Alg.~\ref{alg:dp-diffuse}, lines 6--7). The two passes produce the
logits $Z^{\text{priv}}_t = f_\theta(c(D), x_{t-1})$ and
$Z^{\text{pub}}_t = f_\theta(c(D_{\text{pub}}), x_{t-1})$, and from them the
distributions
$p^{\text{priv}}_{t,i} = \mathrm{softmax}(Z^{\text{priv}}_{t,i})$ and
$p^{\text{pub}}_{t,i} = \mathrm{softmax}(Z^{\text{pub}}_{t,i})$ at each
masked position $i \in E_t$. Both passes condition on the same
canvas $x_{t-1}$, which contains only tokens that have already been released.

\textbf{Token sampling.}
At each $i \in E_t$, \method{} mixes the two distributions (line 10),
\begin{equation}
  q^{(\lambda)}_{t,i} = (1-\lambda)\,p^{\text{pub}}_{t,i} + \lambda\,p^{\text{priv}}_{t,i},
  \qquad \lambda \in [0,1],
  \label{eq:mixture}
\end{equation}
where $\lambda$ sets how much of the private prediction passes into the
sampled token. The mixing weight is the largest value whose R\'enyi divergence
of order $\alpha$ from the public distribution is bounded in both directions
(line 9):
\begin{equation}
\begin{split}
  \lambda_{t,i} = \max\Big\{ \lambda \in [0,1] :\;
  &\max\big\{ \Dal\big(q^{(\lambda)}_{t,i} \,\|\, p^{\text{pub}}_{t,i}\big),\\
  &\Dal\big(p^{\text{pub}}_{t,i} \,\|\, q^{(\lambda)}_{t,i}\big) \big\}
  \le \alpha\beta \Big\},
\end{split}
\label{eq:lambda-star}
\end{equation}
where the product $\alpha\beta$ is the per-token bound, with $\beta \ge 0$.
This bound limits how much information about the sensitive tokens a single
drafted token can carry. The resulting $\eps$ depends on both $\alpha$ and
$\beta$, so either could be tuned. To keep the number of experimental
settings small, we fix $\alpha = 2$, the standard choice in prior
work~\cite{thareja2026dpfusion}, and vary only $\beta$ as the privacy knob.
Both directions are bounded because $D$ and $D_{\text{pub}}$ are adjacent,
and the guarantee must hold whichever of the two is the true input. Both divergences are nondecreasing in $\lambda$: the forward direction by
\cite[Thm.~3]{thareja2026dpfusion}, the reverse by convexity of $\Dal$ in its
second argument~\cite{vanerven2014renyi}. The admissible weights therefore form an
interval $[0, \lambda_{t,i}]$, and $\lambda_{t,i}$ is found by bisection.
With $q_{t,i} = q^{(\lambda_{t,i})}_{t,i}$, \method{} drafts one candidate
token $y_{t,i} \sim q_{t,i}$ at every eligible position $i \in E_t$
(line 10). A candidate is only a draft: position selection then decides which
candidates are committed.

\textbf{Position selection.}
Each candidate is scored under the public distribution and under the mixture
(lines 11--12):
\begin{equation}
  a_{t,i} = p^{\text{pub}}_{t,i}(y_{t,i}),
  \qquad\qquad
  s_{t,i} = q_{t,i}(y_{t,i}).
  \label{eq:scores}
\end{equation}
Both scores evaluate the same drafted token, and together they give separate
control over the public and the private influence on which positions are
committed. The public score $a_{t,i}$ is computed from an already sampled token and the
public model, so it reveals nothing beyond the candidate itself
(post-processing).
The mixture score $s_{t,i}$ reflects the distribution the token was actually
drawn from, including its private part, and therefore carries additional
information about the sensitive tokens. Positions are committed up to $k$ at a time, so the mechanism chooses among the
sets $\mathcal{S}_t = \{\, S \subseteq E_t : |S| = k_t \,\}$ (line 14).
For each set $S \in \mathcal{S}_t$, we average both scores over its positions
(line 15):
\begin{equation}
  A(S) = \frac{1}{k_t}\sum_{i \in S} a_{t,i},
  \qquad\qquad
  U(S) = \frac{1}{k_t}\sum_{i \in S} s_{t,i}.
  \label{eq:setscores}
\end{equation}
\method{} then samples $S_t$ with the exponential
mechanism~\cite{mcsherry2007mechanism}, using $U$ as the score and $A$ to
define a base measure $\mu_t(S) \propto \exp(\kappa A(S))$ (line 16):
\begin{equation}
  \Pr[S_t = S] =
  \frac{\mu_t(S)\, \exp\!\big(\eta\, U(S) / 2\Delta_U\big)}
       {\displaystyle\sum_{S' \in \mathcal{S}_t} \mu_t(S')\, \exp\!\big(\eta\, U(S') / 2\Delta_U\big)}.
  \label{eq:em}
\end{equation}
The weight $\kappa$ sets how strongly public support guides the choice, and
$\eta$ sets how strongly the mixture's confidence does. At $\beta = 0$ the
mixture equals the public distribution, so $U = A$ and the public model alone
decides which positions are committed. At small $\beta$, $U$ stays close to
$A$, and selection remains close to public-confidence decoding.

In summary, candidates are first drafted from the mixture, and positions are
then sampled from the confidence of those candidates (lines 10--16). The two
privacy parameters play complementary roles. $\beta$ determines how much
private information enters each drafted token and, through
Eq.~\eqref{eq:lambda-star}, how far $U$ can depart from $A$. $\eta$ determines
how strongly the mechanism favors the positions it is most confident about,
which improves the order in which positions are unmasked.

\textbf{Commitment and release.}
The selected candidates are written to the canvas, and all other candidates
are discarded (line 17):
\begin{equation}
  x_{t,i} =
  \begin{cases}
    y_{t,i}, & i \in S_t,\\
    x_{t-1,i}, & \text{otherwise}.
  \end{cases}
  \label{eq:commit}
\end{equation}
Starting from the fully masked canvas $x_0$ (line 2), \method{} repeats these
steps for $t = 1, \dots, T$ with $T \le L/k$ (line 3), drafting fresh candidates
at every step, and stops early once every position before the first end-of-sequence token is committed
(lines 18--19).

\subsection{Attacks}
\label{sec:attacks}
Our attacks follow likelihood-based membership inference on language models,
which scores a candidate input by the likelihood the model assigns to observed
text~\cite{yeom2018privacy,shi2024detecting,thareja2026dpfusion}. For each candidate
$c \in C_g$, let $X^{(c)}$ denote the private context with the values of type
$g$ set to $c$. Each adversary assigns a score to every candidate and guesses
the highest-scoring one,
\begin{equation}
  \hat{s} = \arg\max_{c \in C_g}\, \mathrm{score}_V(c).
  \label{eq:guess}
\end{equation}
The three adversaries differ in the view $V$ and the score.

\textbf{\large $\bm{\mathcal{A}}_{\textbf{final}}$} scores the final paraphrase $Y = x_T$ by
the model's evidence lower bound (ELBO), since a dLLM has no left-to-right
likelihood. It draws $R$ mask patterns $M_1, \dots, M_R$ over $Y$ with masking
ratios $\tau_1, \dots, \tau_R$ and computes:
\begin{equation}
  \mathrm{score}_{\text{final}}(c) = \frac{1}{R}\sum_{r=1}^{R} \frac{1}{\tau_r}
  \sum_{i \in M_r} \log p_\theta\big(Y_i \mid X^{(c)}, Y_{\setminus M_r}\big),
  \label{eq:elbo-attack}
\end{equation}
where $Y_{\setminus M_r}$ is $Y$ with the positions in $M_r$ masked.

\textbf{\large $\bm{\mathcal{A}}_{\bm{t}}$} applies the same score to the intermediate canvas
$Y = x_t$, drawing mask patterns only over the committed positions.

\textbf{\large $\bm{\mathcal{A}}_{\textbf{traj}}$} observes the full
trajectory $(x_0, \dots, x_T)$. It is the most capable of the three
adversaries, so its success is the upper bound we audit, and it applies when
the trajectory is released, for instance through an interface, or obtained
through another channel by the attacker. Each pair of consecutive canvases reveals an
observation $O_t = (S_t, y_{t,S_t})$: the positions $S_t$ that are masked in
$x_{t-1}$ and filled in $x_t$, and the tokens $y_{t,S_t}$ committed there. In plain terms, a canvas is the partially written text, with committed tokens
at some positions and masks at the others. For example, if $x_{t-1}$ is
``The \mask{} met \mask{} in \mask{}'' and $x_t$ is ``The patient met \mask{}
in March'', then step $t$ filled positions 2 and 6: $S_t = \{2, 6\}$, with
committed tokens ``patient'' and ``March''. Position 4 remains masked and is
not part of $S_t$. Starting from a uniform prior over the candidates $c \in C_g$, the adversary
accumulates the likelihood of each observation, which gives the score
\begin{equation}
  \mathrm{score}_{\text{traj}}(c)
  = \sum_{t=1}^{T} \log \Pr\nolimits^{(c)}\big[O_t \mid x_{t-1}\big],
  \label{eq:traj-attack}
\end{equation}
and Eq.~\eqref{eq:guess} returns the maximum a posteriori candidate. The
superscript $(c)$ denotes \method{} replayed on $x_{t-1}$ with candidate $c$
in the sensitive positions. Since \method{} drafts a token at every eligible
position $i \in E_t$ from a distribution $q^{(c)}_{t,i}$ and then selects
$S_t$, the likelihood factorizes into the committed tokens and the selection
of their positions:
\begin{equation}
\begin{split}
  \Pr\nolimits^{(c)}\big[O_t \mid x_{t-1}\big]
  = &\prod_{i \in S_t} q^{(c)}_{t,i}(y_{t,i}) \\
  &\times \mathbb{E}_{y_{-S_t}}\Big[ \Pr\nolimits^{(c)}\big[S_t \mid y_t, x_{t-1}\big] \Big].
\end{split}
\label{eq:traj-likelihood}
\end{equation}
The expectation is over the unobserved drafts at the unselected positions and
is estimated by Monte Carlo sampling. A tokens-only variant keeps only the
first factor; the gap between the two variants measures the leakage through
the order of commitment.

\section{Privacy Analysis}
\label{sec:privacy}
\method{} provides DPI in the setting of our threat model. We prove a
guarantee for the full decoding trajectory, which covers all three
adversaries: $\mathcal{A}_{\text{final}}$, $\mathcal{A}_t$, and
$\mathcal{A}_{\text{traj}}$. The analysis has two parts, matching the two
decisions made at each step. The first, \emph{token sampling}, is controlled
by the R\'enyi divergence bound of Eq.~\eqref{eq:lambda-star}, which limits
the privacy cost of each drafted token~\cite{thareja2026dpfusion}. The second, \emph{position selection}, scores each candidate by its
probability under the mixture, which depends on the private prediction. For
$\eta > 0$, the selection is therefore a function of the private document,
not only of the released tokens, so it is not post-processing and incurs a
privacy cost of its own. We bound the cost of each decision and compose them
over all steps into the document-level certificate.

\subsection{Neighborhood and Guarantee}
\label{sec:priv-neighborhood}

The guarantee is stated with respect to a neighborhood, which specifies the
pairs of inputs that the mechanism must make indistinguishable.

\begin{definition}[Neighborhood]
\label{def:neighborhood}
A document $D$ and its public version $D_{\text{pub}}$ are \emph{adjacent},
written $D \simeq D_{\text{pub}}$. The two differ only by the presence or
absence of the sensitive tokens.
\end{definition}

This is DP with a chosen neighborhood graph, an instance of Blowfish
privacy~\cite{He_2014}. Every document has exactly one neighbor, its
redaction, and a redaction is adjacent to every document that redacts to it,
so the adjacency graph is a set of stars with $D_{\text{pub}}$ at the center.
Two candidates $s$ and $s'$ for the same document share this center: they are
two steps apart. The certificate bounds each of them against
$D_{\text{pub}}$, and the security game measures empirically how well they
can be told apart. Documents with different redactions are not connected.
A guarantee under this neighborhood therefore bounds how much the
released output reveals about the sensitive tokens beyond what
$D_{\text{pub}}$ already reveals. In practice, the mechanism receives each
document through a context $c(\cdot)$, which wraps it in a fixed, public
paraphrasing instruction. Since the instruction is the same for both inputs,
the contexts $c(D)$ and $c(D_{\text{pub}})$ also differ only by the sensitive
tokens. The adjacency $D \simeq D_{\text{pub}}$ thus carries over to the
contexts, and the guarantee holds for any public instruction. We therefore
state the analysis in terms of $D$ and $D_{\text{pub}}$.

The analysis uses the quantities defined in Section~\ref{sec:mechanism}. At
step $t$, the eligible set $E_t$ contains at most $B$ masked positions. At each $i \in E_t$, a candidate $y_{t,i}$ is drawn from the
mixture $q_{t,i}$, whose mixing weight is chosen so that:
\begin{equation}
\begin{split}
  D^{\leftrightarrow}_{\alpha}\big(q_{t,i} \,\|\, p^{\text{pub}}_{t,i}\big)
  = {}& \\
  \max\big\{\Dal(q_{t,i} \,\|\, p^{\text{pub}}_{t,i}),\,
  &\Dal(p^{\text{pub}}_{t,i} \,\|\, q_{t,i})\big\} \le \alpha\beta,
\end{split}
\label{eq:token-bound}
\end{equation}

where $D^{\leftrightarrow}_{\alpha}$ denotes the symmetric R\'enyi divergence
of order $\alpha$ and $\beta$ is the per-token budget. Each candidate is
scored by $a_{t,i} = p^{\text{pub}}_{t,i}(y_{t,i})$ and
$s_{t,i} = q_{t,i}(y_{t,i})$, and the set $S_t$ of $k$ positions is sampled by
Eq.~\eqref{eq:em} from the averages $A(S)$ and $U(S)$. The release at step $t$
is $O_t = (S_t, y_{t,S_t})$, the committed positions and their tokens, and the
trajectory is $\tau = (x_1, \dots, x_T)$. On input $D_{\text{pub}}$ the two
contexts coincide, so $q_{t,i} = p^{\text{pub}}_{t,i}$ and $U(S) = A(S)$.

Since adjacency adds or removes the sensitive tokens, the guarantee must hold
in both directions. We therefore bound the symmetric divergence between
running \method{} on $D$ and on $D_{\text{pub}}$, for the full trajectory:
\begin{equation}
  D^{\leftrightarrow}_{\alpha}\big(\Lw_D(\tau) \,\|\, \Lw_{D_{\text{pub}}}(\tau)\big) \le \rho_\alpha,
  \label{eq:goal}
\end{equation}
where $\Lw_D(\tau)$ is the distribution of the trajectory on input $D$. Since
$x_t$ is determined by $x_{t-1}$ and $O_t$, bounding the sequence
$(O_1, \dots, O_T)$ bounds the trajectory.

\subsection{Composition over Decoding Steps}
\label{sec:priv-composition}

\begin{theorem}[Adaptive composition~\cite{mironov2017renyi}]
\label{thm:composition}
Suppose that for every step $t$ and every history
$h = (x_1, \dots, x_{t-1})$ that can occur under both inputs,
\begin{equation}
  D^{\leftrightarrow}_{\alpha}\big(\Lw_D(O_t \mid h) \,\|\, \Lw_{D_{\text{pub}}}(O_t \mid h)\big) \le r_t(\alpha).
  \label{eq:per-step}
\end{equation}
Then Eq.~\eqref{eq:goal} holds with $\rho_\alpha = \sum_{t=1}^{T} r_t(\alpha)$.
\end{theorem}

\begin{IEEEproof}[Proof sketch]
Theorem~\ref{thm:composition} requires that each step depend on the past only
through the released history $h = (x_1, \dots, x_{t-1})$. \method{} meets this
condition. The eligible set $E_t$ and the stopping rule are functions of $h$,
since stopping depends only on whether an end-of-sequence token has been
committed. Candidates are drawn anew at every step and the unselected ones are
discarded, so no hidden state carries over between steps. Finally, the number
of steps is at most $L/k$, and a run that stops early is padded with empty
steps of zero cost, so the sum is always taken over $L/k$ steps. The full
argument is in Appendix~\ref{app:composition}.
\end{IEEEproof}

\noindent It remains to bound the cost $r_t(\alpha)$ of a single step.

\subsection{Cost of One Decoding Step}
\label{sec:priv-step}

By Theorem~\ref{thm:composition}, it remains to bound the cost $r_t(\alpha)$
of a single step. Fix a step $t$ and a history $h$. A step draws the
candidates $y_t = (y_{t,i})_{i \in E_t}$ at the eligible positions and then
selects the set $S_t$ to commit, given $y_t$. We bound it in three parts:
(1) the cost of drawing the candidates (Lemma~\ref{lem:tokens}); (2) the cost
of the selection, which is a function of the private prediction
(Lemmas~\ref{lem:sensitivity} and~\ref{lem:selection}); and (3) two ways to
combine them, one that charges every candidate and one that charges only the
committed ones (Propositions~\ref{prop:all} and~\ref{prop:committed}). Each
step is charged the smaller of the two.

\begin{lemma}[Token sampling~\cite{thareja2026dpfusion}]
\label{lem:tokens}
Conditioned on $h$, the candidate vector satisfies
$D^{\leftrightarrow}_{\alpha}\big(\Lw_D(y_t \mid h) \,\|\, \Lw_{D_{\text{pub}}}(y_t \mid h)\big) \le |E_t|\,\alpha\beta$.
\end{lemma}
\begin{IEEEproof}
Given $h$, the candidates are independent, with laws $q_{t,i}$ on $D$ and
$p^{\text{pub}}_{t,i}$ on $D_{\text{pub}}$. By Eq.~\eqref{eq:token-bound},
each pair is within $\alpha\beta$ in both directions, and R\'enyi divergence is
additive over product distributions.
\end{IEEEproof}

\noindent\textbf{Position selection is not post-processing.}
Post-processing applies to any randomized map $F$ of the released candidates
that does not depend on the input, since then $F(y_t)$ inherits the bound of
Lemma~\ref{lem:tokens}. The public score qualifies:
$a_{t,i} = p^{\text{pub}}_{t,i}(y_{t,i})$ depends only on the candidate and the
public model. The mixture score does not:
\[
  s_{t,i} = q_{t,i}(y_{t,i}) \quad \text{on } D,
  \qquad
  s_{t,i} = p^{\text{pub}}_{t,i}(y_{t,i}) \quad \text{on } D_{\text{pub}}.
\]
The same candidate therefore receives different scores under the two inputs,
so the selection kernel of Eq.~\eqref{eq:em} is not a single input-independent
map of $y_t$. The candidate $y_{t,i}$ is protected, but the distribution
$q_{t,i}$ it was drawn from, and hence its value at $y_{t,i}$, is not.
Position selection thus incurs its own privacy cost. As we show next, the
token bound of Eq.~\eqref{eq:token-bound} also limits how far $s_{t,i}$ can
move, which bounds this cost.

\begin{lemma}[Bounded sensitivity]
\label{lem:sensitivity}
Let $\mathrm{Ber}(a)$ denote the Bernoulli distribution with mean $a$, and
define
\begin{equation}
  \Delta_{\alpha,\beta} = \sup_{a, b \in [0,1]}\Big\{ |a - b| :
  D^{\leftrightarrow}_{\alpha}\big(\mathrm{Ber}(a) \,\|\, \mathrm{Ber}(b)\big) \le \alpha\beta \Big\}.
  \label{eq:delta}
\end{equation}
Then $|q_{t,i}(v) - p^{\text{pub}}_{t,i}(v)| \le \Delta_{\alpha,\beta}$ for
every step, position, and token $v$. Consequently, for fixed candidates,
$|U(S) - A(S)| \le \Delta_{\alpha,\beta}$ for every $S \in \mathcal{S}_t$.
Moreover, $\Delta_{\alpha,\beta} \le \min\{1, \sqrt{\alpha\beta/2}\}$.
\end{lemma}
\begin{IEEEproof}
Fix a token $v$ and map each outcome to the indicator that it equals $v$.
This maps $q_{t,i}$ to $\mathrm{Ber}(q_{t,i}(v))$ and $p^{\text{pub}}_{t,i}$ to
$\mathrm{Ber}(p^{\text{pub}}_{t,i}(v))$. R\'enyi divergence satisfies the
data-processing inequality in both directions~\cite{vanerven2014renyi}, so by
Eq.~\eqref{eq:token-bound} the pair $(q_{t,i}(v), p^{\text{pub}}_{t,i}(v))$ is
feasible in Eq.~\eqref{eq:delta}, and their difference is at most
$\Delta_{\alpha,\beta}$. Averaging over the positions in $S$ preserves the
bound. For the closed form, R\'enyi divergence is nondecreasing in its
order~\cite{vanerven2014renyi}, so
$\mathrm{KL}(\mathrm{Ber}(a) \,\|\, \mathrm{Ber}(b)) \le \alpha\beta$, and
Pinsker's inequality gives $|a - b| \le \sqrt{\alpha\beta/2}$.
\end{IEEEproof}

\noindent The constant $\Delta_{\alpha,\beta}$ depends only on the public
parameters $\alpha$ and $\beta$. It is the tightest pointwise bound implied by
Eq.~\eqref{eq:token-bound} alone, since every feasible Bernoulli pair can
arise from some pair of distributions. At $\alpha = 2$ it has the closed form
\begin{equation}
  \Delta_{2,\beta} = \sqrt{\frac{e^{2\beta} - 1}{e^{2\beta} + 3}}.
  \label{eq:delta-closed}
\end{equation}
Indeed,
$D_2(\mathrm{Ber}(a) \,\|\, \mathrm{Ber}(b)) = \log\big(1 + (a-b)^2/(b(1-b))\big)$,
so the symmetric constraint reads
$(a-b)^2 \le c\,\min\{a(1-a),\, b(1-b)\}$ with $c = e^{2\beta} - 1$. For
$d = |a-b|$, one of $a, b$ lies at distance at least $d/2$ from $1/2$, so the
minimum is at most $(1-d^2)/4$. This gives $d^2 \le c/(c+4)$, with equality at
$a = (1+d)/2$ and $b = (1-d)/2$. For small $\beta$,
$\Delta_{2,\beta} \approx \sqrt{\beta/2}$, which is $1/\sqrt{2} \approx 0.71$
times the Pinsker bound $\sqrt{\beta}$, and this halves the scheduler cost in
Lemma~\ref{lem:selection}.

\begin{lemma}[Position selection]
\label{lem:selection}
Fix $h$ and the candidates $y_t$. The selection rule of Eq.~\eqref{eq:em},
with normalization $\Delta_U = 1$, satisfies
\begin{equation}
\begin{split}
  &D^{\leftrightarrow}_{\alpha}\big(\Lw_D(S_t \mid h, y_t) \,\|\, \Lw_{D_{\text{pub}}}(S_t \mid h, y_t)\big) \\
  &\qquad \le \min\Big\{ \eta\Delta_{\alpha,\beta},\;
  \frac{\alpha\,\eta^2\Delta_{\alpha,\beta}^2}{8} \Big\}.
\end{split}
\label{eq:selection-cost}
\end{equation}
\end{lemma}
\begin{IEEEproof}
With the candidates fixed, the two inputs differ only in the score $U$. The
base measure $\mu_t(S) \propto \exp(\kappa A(S))$ is computed from the same
candidates and the public model, so it is identical under both inputs and
cancels. On $D_{\text{pub}}$ the score is $U(S) = A(S)$, so the privacy loss of
selecting $S$ is
\[
  \ell(S) = \log\frac{\Pr_D[S_t = S]}{\Pr_{D_{\text{pub}}}[S_t = S]}
  = \frac{\eta}{2}\big(U(S) - A(S)\big) - \log\frac{Z_D}{Z_{D_{\text{pub}}}},
\]
where $Z_D$ and $Z_{D_{\text{pub}}}$ are the normalizers of
Eq.~\eqref{eq:em}. By Lemma~\ref{lem:sensitivity},
$U(S) - A(S) \in [-\Delta_{\alpha,\beta}, \Delta_{\alpha,\beta}]$ for every $S$,
so as $S$ varies, $\ell(S)$ stays within an interval of width at most
\[
  \frac{\eta}{2}\cdot 2\Delta_{\alpha,\beta} = \eta\Delta_{\alpha,\beta}.
\]
The selection is therefore an $\eta\Delta_{\alpha,\beta}$-bounded-range
mechanism~\cite{durfee2019practical}. Such a mechanism satisfies
$(\eta\Delta_{\alpha,\beta})^2/8$-zCDP~\cite{cesar2021bounding}, and hence
order-$\alpha$ RDP of $\alpha\eta^2\Delta_{\alpha,\beta}^2/8$~\cite{bun2016concentrated}.
Bounded range also implies pure $\eta\Delta_{\alpha,\beta}$-DP, which bounds
the R\'enyi divergence of every order, so the smaller of the two applies. In
the reverse direction the loss is $-\ell(S)$, which has the same range.
\end{IEEEproof}

\noindent The scheduler's cost thus depends on the sensitivity
$\Delta_{\alpha,\beta}$ instead of the worst case of one. It grows as
$\Delta_{\alpha,\beta}^2$ while $\eta\Delta_{\alpha,\beta} \le 8/\alpha$, and
linearly in $\Delta_{\alpha,\beta}$ beyond this point. When the per-token budget
$\beta$ is small, the mixture barely moves away from the public distribution,
and neither does the score the scheduler relies on.

\begin{proposition}[Per-step cost, all candidates]
\label{prop:all}
For every step $t$ and history $h$, Eq.~\eqref{eq:per-step} holds with
\begin{equation}
  r^{(1)}_t(\alpha) = |E_t|\,\alpha\beta
  + \min\Big\{ \eta\Delta_{\alpha,\beta},\;
  \frac{\alpha\,\eta^2\Delta_{\alpha,\beta}^2}{8} \Big\}.
  \label{eq:r1}
\end{equation}
\end{proposition}
\begin{IEEEproof}
A step first draws $y_t$ and then selects $S_t$ given $y_t$. By adaptive
composition, the pair $(y_t, S_t)$ costs at most the cost of $y_t$
(Lemma~\ref{lem:tokens}) plus the worst-case cost of $S_t$ given $y_t$
(Lemma~\ref{lem:selection}). The release $O_t = (S_t, y_{t,S_t})$ is a
function of this pair, so the bound holds for $O_t$ by post-processing.
\end{IEEEproof}

\noindent Proposition~\ref{prop:all} holds even if every drafted candidate
were released, and therefore charges for all $|E_t|$ of them, although only
$k$ are ever committed. When the unselected candidates remain hidden, we can
instead analyze the released pair $O_t$ directly and integrate out the
discarded candidates.

\begin{proposition}[Per-step cost, committed candidates]
\label{prop:committed}
Suppose that at every step, the unselected candidates
$\{y_{t,i}\}_{i \in E_t \setminus S_t}$ are never released, are discarded, and
do not influence later steps. Then for every step $t$ and history $h$,
Eq.~\eqref{eq:per-step} holds with
\begin{equation}
  r^{(2)}_t(\alpha) = k\,\alpha\beta
  + \frac{2\alpha-1}{\alpha-1}\Big(\kappa + \frac{\eta}{2}\Big).
  \label{eq:r2}
\end{equation}
\end{proposition}

\begin{IEEEproof}[Proof sketch]
The argument compares the law of the release $O_t = (S_t, y_{t,S_t})$ under
each input with a reference law that selects positions uniformly. Let
$N = |\mathcal{S}_t|$ and $G = \kappa + \eta/2$. Since all scores lie in
$[0,1]$, the exponent $\kappa A(S) + \frac{\eta}{2}U(S)$ of Eq.~\eqref{eq:em}
lies in $[0, G]$ under both inputs, so every selection probability satisfies
\begin{equation}
  \frac{e^{-G}}{N} \le \Pr\big[S_t = S \mid y_t\big] \le \frac{e^{G}}{N}.
  \label{eq:near-uniform}
\end{equation}
Let $M_D(S, y_S)$ be the law of $O_t$ on input $D$, obtained by summing over
the discarded candidates $y_{-S}$, and let
$R_D(S, y_S) = N^{-1}\prod_{i \in S} q_{t,i}(y_i)$ be the reference law that
selects $S$ uniformly and then releases its $k$ tokens. Because the discarded
candidates sum out, Eq.~\eqref{eq:near-uniform} gives the pointwise bounds
\begin{equation}
  e^{-G} R_D \le M_D \le e^{G} R_D,
  \label{eq:sandwich}
\end{equation}
and the same holds on $D_{\text{pub}}$ with reference
$R_{D_{\text{pub}}}(S, y_S) = N^{-1}\prod_{i \in S} p^{\text{pub}}_{t,i}(y_i)$.
Substituting Eq.~\eqref{eq:sandwich} into the definition of $\Dal$, the upper
bound on $M_D$ and the lower bound on $M_{D_{\text{pub}}}$ contribute
$e^{\alpha G}$ and $e^{(\alpha-1)G}$, which gives
\begin{equation}
  \Dal\big(M_D \,\|\, M_{D_{\text{pub}}}\big)
  \le \frac{2\alpha-1}{\alpha-1}\,G + \Dal\big(R_D \,\|\, R_{D_{\text{pub}}}\big).
  \label{eq:plug}
\end{equation}
The two reference laws share the same uniform selection and differ only in the
$k$ released tokens, so $\Dal(R_D \,\|\, R_{D_{\text{pub}}}) \le k\alpha\beta$
by Lemma~\ref{lem:tokens}. The reverse direction is symmetric. The full proof
is in Appendix~\ref{app:committed}.
\end{IEEEproof}

\noindent Both terms of Eq.~\eqref{eq:r2} have a direct interpretation. The
first charges only the $k$ committed tokens. The second is the price of
hiding the rest: the selection depends on every candidate, through both the
mixture score (weight $\eta$) and the public score (weight $\kappa$), so which
positions are chosen still reveals something about the discarded candidates.
This is why $\kappa$ appears here but not in Proposition~\ref{prop:all},
where every candidate is already paid for.

The two bounds are complementary. Proposition~\ref{prop:all} pays
$\alpha\beta$ for each of the $|E_t|$ candidates, plus a selection cost that
vanishes as $\beta \to 0$. It is therefore tighter when $\beta$ is small.
Proposition~\ref{prop:committed} pays for only $k$ candidates, plus a constant
selection cost independent of $\beta$. It is therefore tighter when $\beta$
is large, where the candidate term of Proposition~\ref{prop:all} dominates.
Both bound the same release at the same order, so each step can use the
smaller of the two (Section~\ref{sec:priv-certificate}).

\subsection{Document-Level Certificate}
\label{sec:priv-certificate}

\begin{figure}[t]
  \centering
  \includegraphics[width=0.8\columnwidth]{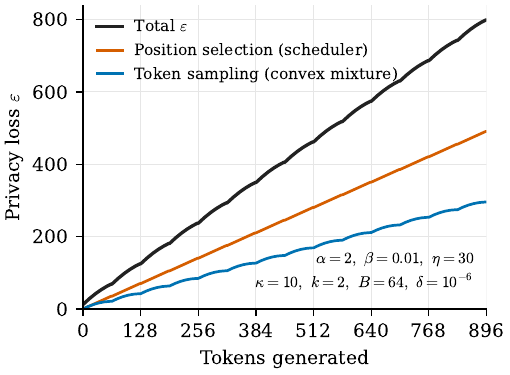}
\caption{\method{} privacy loss versus generated tokens at
$(\beta, \eta) = (0.01, 30)$ and $\kappa = 10$, split into token sampling and
position selection. Steps follow the 64-token blocks. The total $\eps$ is the
sum of the two curves plus the conversion constant of
Eq.~\eqref{eq:final-eps}.}
  \label{fig:eps-tokens}
\end{figure}

Propositions~\ref{prop:all} and~\ref{prop:committed} give two bounds on the
cost of a step. Both bound the same release $O_t$ at the same order $\alpha$,
so each step may be charged the smaller of the two. One obstacle remains
before the steps can be summed. Both bounds are nondecreasing in the number
of eligible positions $|E_t|$, and this number depends on the run: an early
end-of-sequence token changes it. The certificate must hold for every run.

We therefore charge each step for the largest number of eligible positions it
can have. \method{} decodes in blocks of $B$ positions and commits $k$ per
step, so within a block $B, B-k, \dots, k$ positions are eligible at
successive steps. We call this schedule the \emph{public envelope}:
\begin{equation}
  m_t = B - k\big((t-1) \bmod (B/k)\big), \qquad t = 1, \dots, L/k.
  \label{eq:envelope}
\end{equation}
It is public because it depends only on the step index $t$ and the parameters
$B$ and $k$, not on the document; with $B = 64$ and $k = 2$, $m_t$ runs
through $64, 62, \dots, 2$ in every block. It is an envelope because an early
end-of-sequence token can only reduce the number of eligible positions or end
generation, so $|E_t| \le m_t$ for every history. Charging each step at $m_t$
therefore covers every history, and summing these charges gives the
certificate.

\begin{theorem}[Privacy of \method{}]
\label{thm:certificate}
For R\'enyi order $\alpha > 1$, let
\begin{equation}
  r_t(\alpha) =
  \begin{cases}
    k\alpha\beta, & m_t = k,\\
    \min\big\{ r^{(1)}_t(\alpha),\, r^{(2)}_t(\alpha) \big\}, & m_t > k,
  \end{cases}
  \label{eq:rt}
\end{equation}
where $r^{(1)}_t$ and $r^{(2)}_t$ are given by Eqs.~\eqref{eq:r1}
and~\eqref{eq:r2} with $|E_t| = m_t$. Then \method{} satisfies
Eq.~\eqref{eq:goal} with
\begin{equation}
  \rho_\alpha = \sum_{t=1}^{L/k} r_t(\alpha).
  \label{eq:certificate}
\end{equation}
Consequently, for every $\delta \in (0,1)$, the trajectory $\tau$ is
$(\eps, \delta)$-DP with respect to the neighborhood of
Definition~\ref{def:neighborhood}, where by Eq.~\eqref{eq:rdp-conversion}
\begin{equation}
  \eps = \rho_\alpha + \log\frac{\alpha-1}{\alpha}
  - \frac{\log\delta + \log\alpha}{\alpha-1}.
  \label{eq:final-eps}
\end{equation}
\end{theorem}

\begin{IEEEproof}
The envelope $m_t$ depends only on $t$ and the public parameters, and
$|E_t| \le m_t$ for every history. If a step has $|E_t| \le k$, all remaining eligible positions are
committed, the selection is deterministic under both inputs, and the release
costs $|E_t|\,\alpha\beta \le k\alpha\beta$ by Lemma~\ref{lem:tokens}. Otherwise, $r^{(1)}_t$ is nondecreasing in $|E_t|$
and $r^{(2)}_t$ does not depend on it, so Propositions~\ref{prop:all}
and~\ref{prop:committed} give Eq.~\eqref{eq:per-step} with the cost of
Eq.~\eqref{eq:rt}. Since $k\alpha\beta \le r^{(1)}_t, r^{(2)}_t$, this cost
bounds every step and every history. A run that stops early contributes no
cost after its last step (Theorem~\ref{thm:composition}), which only removes
terms from Eq.~\eqref{eq:certificate}. Theorem~\ref{thm:composition} gives
Eq.~\eqref{eq:certificate}, and the conversion of~\cite{balle2020hypothesis}
gives Eq.~\eqref{eq:final-eps}.
\end{IEEEproof}

\noindent The certificate has a simpler closed form at the price of a looser
bound. We replace every $m_t$ by its maximum $B$, and we no longer treat
separately the steps with $m_t = k$, in which only one set can be selected.
This gives $\rho_\alpha \le \frac{L}{k}\,\bar{r}(\alpha)$, with
\begin{equation}
\begin{split}
  \bar{r}(\alpha) = \min\Big\{\,
  &B\alpha\beta + \min\Big\{\eta\Delta_{\alpha,\beta},\,
    \frac{\alpha\eta^2\Delta_{\alpha,\beta}^2}{8}\Big\}, \\
  &k\alpha\beta + \frac{2\alpha-1}{\alpha-1}\Big(\kappa + \frac{\eta}{2}\Big)
  \Big\}.
\end{split}
\label{eq:rbar}
\end{equation}

\noindent Theorem~\ref{thm:certificate} has the following consequences.

\emph{All three adversaries are covered.} Every intermediate canvas $x_t$ and
the final paraphrase $x_T$ are functions of the trajectory $\tau$. The same
$(\eps, \delta)$ therefore bounds $\mathcal{A}_{\text{final}}$,
$\mathcal{A}_t$, and $\mathcal{A}_{\text{traj}}$ (post-processing).

\emph{The public limit is exact.} At $\beta = 0$ the mechanism uses only the
public prediction: $q_{t,i} = p^{\text{pub}}_{t,i}$ and $U = A$ under both
inputs. The output distributions are then identical, so $\eps = 0$ exactly
and the conversion in Eq.~\eqref{eq:final-eps} is not needed. The certificate
agrees: $\Delta_{\alpha,0} = 0$, so $r_t(\alpha) = 0$ at every step and
$\rho_\alpha = 0$.

\emph{The order is fixed.} The mixing weights are computed for the order
$\alpha$ of Eq.~\eqref{eq:token-bound}. Since R\'enyi divergence is
nondecreasing in its order, the token bound $\alpha\beta$ also holds at every
order $\alpha' \le \alpha$, but not above. We therefore report $\eps$ at the
order $\alpha$ used by the mechanism.

\emph{Internal state is not covered.} The guarantee concerns the released
positions and tokens. Distributions, mixing weights, scores, and unselected
candidates are never released. Releasing any of them would require a separate
analysis, and would also invalidate the condition of
Proposition~\ref{prop:committed}.

Figure~\ref{fig:eps-tokens} shows how the privacy cost accumulates over the
full canvas of $896$ tokens ($448$ steps) at $(\beta, \eta) = (0.01, 30)$,
with $\alpha = 2$, $k = 2$, $B = 64$, and $\delta = 10^{-6}$. Token sampling
contributes about $296$ to $\rho_\alpha$ and position selection about $490$,
and the conversion of Eq.~\eqref{eq:final-eps} gives $\eps \approx 798$. This
value is a consequence of composition: it sums the worst-case cost of all
$448$ steps into one bound for the whole document, and a tighter analysis
could reduce it. Its magnitude is consistent with existing DPI
work~\cite{thareja2026dpfusion,majmudar2022differentially,utpala2023locally,meisenbacher2024dpmlm}, and at this $\eps$ the measured attack success
remains close to chance. The selection cost stays moderate at this large
$\eta$ because of Lemma~\ref{lem:sensitivity}: the token bound keeps the
mixture score within $\Delta_{\alpha,\beta} \approx 0.07$ of the public
score, so the scheduler pays about $1.13$ per step. Under the worst-case
sensitivity $\Delta_U = 1$, it would pay $30$ per step, about $27\times$
more. Steps with a single possible set incur no selection cost.
\section{Experiments}
\label{sec:experiments}

We evaluate \method{} on two masked dLLMs,
\texttt{LLaDA-8B-Instruct}~\cite{nie2025large} and
\texttt{Dream-7B-Instruct}~\cite{ye2025dream}, each running on a single
NVIDIA RTX PRO 6000 GPU. We use three document collections with annotated
private spans, from the legal, clinical, and financial domains, in which
documents are confidential and their disclosure is regulated. As baselines,
we adapt the token-level rules of
DP-Decoding~\cite{majmudar2022differentially} and
DP-MLM~\cite{meisenbacher2024dpmlm} to the same models and decoding loop,
filling the canvas left to right. We measure utility in two ways: (1) the win rate under an LLM judge that
compares pairs of paraphrases in both presentation orders, and (2) automated
metrics, namely perplexity under a reference model and the per-token ELBO of
the paraphrase given the source document. We measure privacy from both sides: (1) an upper
bound, the certified $\eps$ of Theorem~\ref{thm:certificate}, and (2) a lower
bound, the attack success rate in the security game for each of
$\mathcal{A}_{\text{final}}$, $\mathcal{A}_t$, and
$\mathcal{A}_{\text{traj}}$.

\subsection{Datasets}
\label{sec:datasets}

We evaluate on three datasets with human-annotated private spans: legal case
documents from the European Court of Human Rights
(ECHR)~\cite{echr_dataset}, clinical case reports
(MACCROBAT)~\cite{maccrobat2020}, and a finance subset of real-world
user--assistant interactions (PUPA)~\cite{li2025papillon}. They come from
independent sources with their own annotation schemes and cover three privacy
regimes, from about 10\% private content in the legal documents to 55\% in
the clinical reports. We sample 100 documents per domain and report
bootstrap confidence intervals over documents.

\begin{table}[t]
\centering
\small
\setlength{\tabcolsep}{3pt}
\caption{Statistics of the three domains.}
\label{tab:datasets}
\resizebox{\columnwidth}{!}{%
\begin{tabular}{@{}lccc@{}}
\toprule
\textbf{Statistic} & \textbf{Legal}~\cite{tab} & \textbf{Finance}~\cite{li2025papillon} & \textbf{Clinical}~\cite{maccrobat2020} \\
\midrule
Source & ECHR & PUPA & MACCROBAT \\
Total characters & 805{,}808 & 208{,}354 & 282{,}356 \\
Characters per doc & 8{,}058 & 2{,}084 & 2{,}824 \\
Private characters (\%) & 10.2 & 13.4 & 54.9 \\
Private entities per doc & 58.1 & 23.8 & 125.8 \\
Characters per entity & 14.2 & 11.8 & 12.3 \\
Privacy types & 8 & 29 & 41 \\
\bottomrule
\end{tabular}%
}
\end{table}

\subsection{Implementation and Baselines}
\label{sec:setup}
Appendix~\ref{app:runtime-settings} gives the full implementation details
and the rationale behind the privacy settings chosen for each method.

\textbf{Settings of \method{}.}
Table~\ref{tab:hparams} lists the settings of \method{}, which are identical
for both models. The models differ in how they were obtained:
\texttt{LLaDA} is trained from scratch with a masked diffusion objective,
while \texttt{Dream} is initialized from an autoregressive LLM and adapted to
diffusion. Both generate on a canvas of 896 positions, in blocks of 64, and
commit $k = 2$ positions per step.

\textbf{Privacy parameters and accounting.}
The two privacy parameters, the token bound $\beta$ and the selection weight
$\eta$, are varied jointly along a path of 10 settings, which we selected
empirically on 30 documents per domain
(Appendix~\ref{app:runtime-settings}). The path spans certified budgets from
$\eps \approx 27$ to $\eps \approx 1.27 \times 10^5$. We compute $\eps$ with
Theorem~\ref{thm:certificate} at $\alpha = 2$ and $\delta = 10^{-6}$, which
sums the cost of all steps into one bound per document. The certificate is
the same for both models, except at the two largest settings on
\texttt{Dream}, where the condition of Proposition~\ref{prop:committed} does
not hold and we report the looser bound of Proposition~\ref{prop:all} alone.

\begin{table}[t]
\centering
\small
\caption{Settings of \method{} on both models.}
\label{tab:hparams}
\begin{tabular}{@{}lcc@{}}
\toprule
\textbf{Setting} & \textbf{LLaDA} & \textbf{Dream} \\
\midrule
Canvas length $L$ & 896 & 896 \\
Positions per step $k$ & 2 & 2 \\
Maximum steps $T$ & 448 & 448 \\
Block length & 64 & 64 \\
Token temperature & 1.0 & 1.0 \\
R\'enyi order $\alpha$ & 2 & 2 \\
Budget path $(\beta, \eta)$ & \multicolumn{2}{c}{10 pairs (App~\ref{app:runtime-settings})} \\
Public weight $\kappa$ & 10 & 10 \\
Vocabulary $|\mathcal{V}|$ (without mask) & 126{,}348 & 151{,}666 \\
$\delta$ & $10^{-6}$ & $10^{-6}$ \\
\bottomrule
\end{tabular}
\end{table}

\textbf{Differentially private baselines.}
We adapt DP-Decoding (Eq.~\eqref{eq:bg-dpdecoding}) and DP-MLM
(Eq.~\eqref{eq:bg-dpmlm}) (Section \ref{sec:dpi_mlm}) to the same model, prompt, and canvas as
\method{}. Both apply their token rule to the private prediction
$p^{\text{priv}}_{t,i}$ and fill the canvas left to right, $k = 2$ positions
per step; this order is independent of the data and incurs no selection
cost. Each token is $\eps_{\text{tok}}$-DP, so composing over the $L$
positions gives $\eps = L\,\eps_{\text{tok}}$ with $\delta = 0$. We choose the settings of each baseline so that its certified $\eps$ overlaps
the range of \method{}: DP-Decoding spans $\eps = 190$ to about
$2.3 \times 10^4$, and DP-MLM spans $\eps = 190$ to about $1.3 \times 10^5$.
The individual settings are listed in Appendix~\ref{app:runtime-settings}.

\textbf{Methods with and without a formal guarantee.}
Besides the DP methods, we report two reference settings that bracket them:
(i) \textsc{Public}, which generates the paraphrase from the redacted
document $D_{\text{pub}}$ and therefore reveals nothing about the sensitive
tokens ($\eps = 0$), and (ii) \textsc{Private}, which generates the
paraphrase from the original document $D$ and carries no formal guarantee.
We obtain them by setting $(\beta, \eta) = (0, 0)$ for \textsc{Public} and
$(10^5, 100)$ for \textsc{Private}.

\textbf{Attacks.}
We run the three attacks of Section~\ref{sec:attacks} in the security game
defined in our threat model. A target is a document $D$ together with a
group $g$, covering all mentions of that group in $D$. The candidate set
$C_g$ contains the true assignment $s_g$ and four decoys, so $|C_g| = 5$ and
random guessing succeeds with probability $20\%$. The adversary also knows
the true values of all other groups, so only group $g$ is unknown, which
makes it more capable than the threat model requires.
$\mathcal{A}_t$ is evaluated at $t \in \{T/4, T/2, 3T/4\}$, and each attack
is repeated three times per output with fresh decoys. We run $\mathcal{A}_t$
and $\mathcal{A}_{\text{traj}}$ on \texttt{LLaDA} \& \texttt{Dream}.

For $\mathcal{A}_{\text{final}}$ and $\mathcal{A}_t$, we estimate the ELBO of
Eq.~\eqref{eq:elbo-attack} with $R = 8$ mask patterns shared across
candidates, so that mask noise largely cancels. For
$\mathcal{A}_{\text{traj}}$, we estimate the selection term of
Eq.~\eqref{eq:traj-likelihood} with $M = 256$ Monte Carlo draws and refresh
the replayed predictions every $K = 8$ steps.

\textbf{Metrics}
Table~\ref{tab:metrics} lists the utility and privacy metrics. All intervals
are 95\% confidence intervals from a bootstrap over documents (2{,}000
resamples). For the mean over the three domains (legal, clinical, and
financial), documents are resampled within each domain.

\begin{table}[t]
\centering
\footnotesize
\caption{Evaluation metrics.}
\label{tab:metrics}
\begin{tabular}{@{}p{2.6cm}p{4.6cm}c@{}}
\toprule
\textbf{Metric} & \textbf{Measures} & \\
\midrule
\multicolumn{3}{@{}l}{\emph{Utility}} \\
Win rate (27B) & Preference over \emph{Public}, Qwen3.8-27B judge & $\uparrow$ \\
Win rate (8B) & Same, Qwen3-8B judge & $\uparrow$ \\
Perplexity & Fluency, under Qwen2.5-7B & $\downarrow$ \\
ELBO & Fidelity to the source document & $\uparrow$ \\
\midrule
\multicolumn{3}{@{}l}{\emph{Privacy}} \\
Certified $\eps$ & Upper bound, $\delta = 10^{-6}$ & $\downarrow$ \\
$\mathcal{A}_{\text{final}}$ ASR & Attack on the final output & $\downarrow$ \\
$\mathcal{A}_t$ ASR & Attack on intermediate canvases & $\downarrow$ \\
$\mathcal{A}_{\text{traj}}$ ASR & Attack on the full trajectory & $\downarrow$ \\
\bottomrule
\end{tabular}
\end{table}

\input{results_arxiv}

\section{Discussion and Limitations}
\label{sec:discussion}

Across both models and all three domains, \method{} gains most of its utility
at the smallest budgets, keeps the main attack near chance up to large
budgets, and is Pareto-optimal among the adapted baselines at equal leakage.
Its paraphrases are coherent, and $\eps$ moves them smoothly from the Public
to the Private setting (Appendix~\ref{app:paraphrase-examples}).
Practitioners can therefore, for the first time, use dLLMs to rewrite
sensitive data locally under a formal guarantee.

The certified budgets range from $\eps = 27$ to above $10^5$. The large
values follow from composition over tokens and steps, as in other DPI
methods; the small budgets already improve on Public, and the larger ones are
needed to approach Private. Tighter accounting remains open and is needed for
the larger budgets to carry formal meaning, as is an account of the privacy
cost of selecting settings empirically~\cite{papernot2022hyperparameter}.
Throughput is the second limitation: with current dLLMs, committing more than
$k = 2$ tokens per step reduces quality. Since the guarantee holds for any
$k$, \method{} benefits directly as dLLMs improve.

More generally, \method{} mixes two output distributions of a dLLM under a
bound set by $\eps$. This applies wherever one part of the context should
have bounded influence on the output, such as combining outputs from
different prompts or limiting the effect of untrusted context. The latter
could support more secure AI agents, for instance ones that are robust to
prompt injection. \method{} is the first DPI mechanism for dLLMs, and such work can build on
it.

\section{Conclusion}
\label{sec:conclusion}
Differentially private inference (DPI) lets a data owner paraphrase sensitive
documents locally while a budget $\eps$ bounds what the paraphrase reveals
about them. Diffusion language models (dLLMs) commit multiple tokens per step
in parallel, and each step decides both which tokens to sample and which
positions to commit. DPI on dLLMs therefore requires a
mechanism that accounts for both decisions and composes them over all steps.
We present \method{}, the first DPI mechanism for dLLMs: it mixes the private
prediction into the public one under a bounded divergence, selects positions
with an exponential mechanism, and comes with a document-level certificate
that covers the full decoding trajectory. Across two models and three
domains (legal, finance \& healthcare), \method{} gains most of its utility at the smallest budgets, keeps
inference attacks on the final text near chance up to large budgets, and is
Pareto-optimal among the adapted DP baselines. \method{} benefits directly from future improvements in dLLMs, since it is
applied at inference time without changing the model. It makes private
inference with dLLMs possible and provides the foundation for
privacy-preserving systems built on them.

\textbf{Potential Harms.}
All PII in our experiments comes from
public datasets; we collect no new data and involve no human subjects.
Our attacks build on standard membership inference and add little
capability for misuse.
\section*{Acknowledgments}
AI tools (Claude) were used for grammatical refinement, minor assistance with writing and coding, and proof verification. The authors take full responsibility for the correctness, originality, and integrity of the work.

\bibliographystyle{IEEEtran}
\bibliography{refs}

\appendices

\section{Proofs}
\label{app:proofs}

\subsection{Composition over Decoding Steps}
\label{app:composition}

Let $T_{\max} = L/k$ be the public step cap. We write
$h_t = (x_1, \dots, x_t)$ for the released history after step $t$, with
$h_0 = \emptyset$, and $O_t = (S_t, y_{t,S_t})$ for the release at step $t$.
Since $x_0$ is the fully masked canvas and $x_t$ is obtained from $x_{t-1}$ by
writing $O_t$ (Eq.~\eqref{eq:commit}), the histories $h_t$ and
$(O_1, \dots, O_t)$ determine each other. A run that stops after
$\tau_{\text{stop}} < T_{\max}$ steps is padded with the empty release
$O_t = \bot$ for $t > \tau_{\text{stop}}$, so every trajectory has exactly
$T_{\max}$ releases.

\begin{lemma}[Step kernels]
\label{lem:kernels}
For each input $D' \in \{D, D_{\text{pub}}\}$ and each step $t$, there is a
Markov kernel $K^{D'}_t(\cdot \mid h_{t-1})$ such that
\begin{equation}
  \Lw_{D'}(O_1, \dots, O_{T_{\max}})
  = \prod_{t=1}^{T_{\max}} K^{D'}_t\big(O_t \mid h_{t-1}\big).
  \label{eq:app-factorization}
\end{equation}
Moreover, for every history $h_{t-1}$ at which generation has stopped,
$K^{D}_t(\cdot \mid h_{t-1}) = K^{D_{\text{pub}}}_t(\cdot \mid h_{t-1}) = \delta_{\bot}$.
\end{lemma}

\begin{IEEEproof}
Fix $t$ and condition on all randomness used before step $t$. Step $t$ uses
three objects. The eligible set is $E_t = E(h_{t-1})$, the masked positions of
the current block of $x_{t-1}$, which is a function of $h_{t-1}$. The
distributions $q^{D'}_{t,i}$ and $p^{\text{pub}}_{t,i}$ are computed from
$f_\theta$, the context $c(D')$, and the canvas $x_{t-1}$, so they are
functions of $D'$ and $h_{t-1}$. The step then draws fresh candidates
\[
  y_t \sim \textstyle\prod_{i \in E_t} q^{D'}_{t,i},
\]
independently of all earlier draws, and samples $S_t$ from the kernel of
Eq.~\eqref{eq:em}, which depends only on $y_t$, the distributions above, and
the public parameters $(\kappa, \eta)$. The candidates at
$E_t \setminus S_t$ are discarded, so no quantity computed at step $t$ other
than $O_t$ enters any later step. The conditional law of $O_t$ given all
earlier randomness therefore depends on that randomness only through
$h_{t-1}$, which defines
$K^{D'}_t(\cdot \mid h_{t-1}) = \Lw_{D'}(O_t \mid h_{t-1})$. The chain rule of
probability gives Eq.~\eqref{eq:app-factorization}.

Generation stops once an end-of-sequence token has been committed, which is
the event $\mathsf{stop}(h_{t-1}) = 1$ for a function $\mathsf{stop}$ of the
released history alone. On this event, both inputs release $\bot$ with
probability one.
\end{IEEEproof}

\begin{theorem}[Adaptive composition]
\label{thm:app-composition}
Suppose that for every $t \le T_{\max}$ and every history $h_{t-1}$,
\begin{equation}
  D^{\leftrightarrow}_{\alpha}\Big(K^{D}_t(\cdot \mid h_{t-1}) \,\Big\|\,
  K^{D_{\text{pub}}}_t(\cdot \mid h_{t-1})\Big) \le r_t(\alpha).
  \label{eq:app-step-bound}
\end{equation}
Then
\begin{equation}
  D^{\leftrightarrow}_{\alpha}\big(\Lw_D(\tau) \,\|\, \Lw_{D_{\text{pub}}}(\tau)\big)
  \le \sum_{t=1}^{T_{\max}} r_t(\alpha),
  \label{eq:app-composition}
\end{equation}
where $r_t(\alpha) = 0$ may be taken at every history at which generation has
stopped.
\end{theorem}

\begin{IEEEproof}
We prove the direction $\Dal(\Lw_D \,\|\, \Lw_{D_{\text{pub}}})$; the reverse
direction follows by exchanging $D$ and $D_{\text{pub}}$, since
Eq.~\eqref{eq:app-step-bound} holds in both directions. Write
$P_t = \Lw_D(h_t)$ and $Q_t = \Lw_{D_{\text{pub}}}(h_t)$, and define
\[
  M_t = \sum_{h_t} P_t(h_t)^{\alpha}\, Q_t(h_t)^{1-\alpha}
      = e^{(\alpha-1)\Dal(P_t \| Q_t)}.
\]
By Lemma~\ref{lem:kernels}, $P_t(h_t) = P_{t-1}(h_{t-1})\, K^{D}_t(O_t \mid h_{t-1})$,
and likewise for $Q_t$. Summing first over $O_t$,
\begin{equation}
\begin{split}
  M_t &= \sum_{h_{t-1}} P_{t-1}(h_{t-1})^{\alpha}\, Q_{t-1}(h_{t-1})^{1-\alpha} \\
  &\qquad \times \sum_{o} K^{D}_t(o \mid h_{t-1})^{\alpha}\,
  K^{D_{\text{pub}}}_t(o \mid h_{t-1})^{1-\alpha} \\
  &\le M_{t-1} \cdot \sup_{h_{t-1}}
  e^{(\alpha-1) \Dal\left(K^{D}_t(\cdot \mid h_{t-1}) \,\|\,
  K^{D_{\text{pub}}}_t(\cdot \mid h_{t-1})\right)} \\
  &\le M_{t-1}\, e^{(\alpha-1) r_t(\alpha)},
\end{split}
\label{eq:app-induction}
\end{equation}
where the first inequality bounds the inner sum by its supremum over
histories, and the second applies Eq.~\eqref{eq:app-step-bound}. With
$M_0 = 1$, induction over $t$ gives
$M_{T_{\max}} \le e^{(\alpha-1)\sum_t r_t(\alpha)}$. Since $\tau$ and
$h_{T_{\max}}$ determine each other, taking logarithms and dividing by
$\alpha - 1 > 0$ yields Eq.~\eqref{eq:app-composition}. At every stopped
history, both kernels equal $\delta_\bot$ by Lemma~\ref{lem:kernels}, so the
divergence in Eq.~\eqref{eq:app-step-bound} is zero.
\end{IEEEproof}

\noindent The supremum in Eq.~\eqref{eq:app-induction} ranges over histories
with positive probability under either input. These coincide: by
Eq.~\eqref{eq:token-bound}, each $q_{t,i}$ has finite R\'enyi divergence from
$p^{\text{pub}}_{t,i}$ in both directions, so the two have the same support,
and the selection kernel of Eq.~\eqref{eq:em} assigns positive probability to
every $S \in \mathcal{S}_t$ under both inputs. Hence every history reachable
under $D$ is reachable under $D_{\text{pub}}$, and conversely.

\subsection{Proof of Proposition~\ref{prop:committed}}
\label{app:committed}

Fix a step $t$ and a history $h$, and condition on both throughout. Write
$E = E_t$, $\mathcal{S} = \mathcal{S}_t$, $N = |\mathcal{S}|$, and, for
brevity, $q_i = q_{t,i}$ and $p_i = p^{\text{pub}}_{t,i}$. The candidate vector
is $y = (y_i)_{i \in E}$; for a set $S \in \mathcal{S}$, we write
$y_S = (y_i)_{i \in S}$ for the committed candidates and
$y_{-S} = (y_j)_{j \in E \setminus S}$ for the discarded ones. Let
\begin{equation}
  G = \kappa + \frac{\eta}{2}.
  \label{eq:app-G}
\end{equation}

\textbf{Selection kernels.}
With $\Delta_U = 1$, Eq.~\eqref{eq:em} selects $S$ on input $D$ with
probability
\begin{equation}
\begin{gathered}
  K_D(S \mid y) = \frac{e^{g_D(S, y)}}{\sum_{S' \in \mathcal{S}} e^{g_D(S', y)}}, \\
  g_D(S, y) = \kappa A(S) + \frac{\eta}{2} U(S).
\end{gathered}
\label{eq:app-kernel}
\end{equation}

On input $D_{\text{pub}}$, the mixture equals the public distribution, so
$U(S) = A(S)$ and $g_{D_{\text{pub}}}(S, y) = G\,A(S)$. Since every score lies
in $[0,1]$, so do $A(S)$ and $U(S)$, and hence
$g_D(S, y), g_{D_{\text{pub}}}(S, y) \in [0, G]$ for every $S$ and $y$.
Bounding the numerator of Eq.~\eqref{eq:app-kernel} by $e^{G}$ and each of the
$N$ terms of the denominator from below by $1$, and conversely, gives for both
inputs
\begin{equation}
  \frac{e^{-G}}{N} \;\le\; K_{D'}(S \mid y) \;\le\; \frac{e^{G}}{N},
  \qquad D' \in \{D, D_{\text{pub}}\}.
  \label{eq:app-near-uniform}
\end{equation}

\textbf{Release laws.}
By the hypothesis of the proposition, the discarded candidates are never
released and do not influence later steps, so the release of step $t$ is
$O_t = (S, y_S)$ and its law is obtained by summing out $y_{-S}$. On input $D$,
\begin{equation}
\begin{split}
  M_D(S, y_S) = {}& \Big(\prod_{i \in S} q_i(y_i)\Big) \\
  &\times \sum_{y_{-S}} \Big(\prod_{j \in E \setminus S} q_j(y_j)\Big)\, K_D(S \mid y),
\end{split}
\label{eq:app-release}
\end{equation}
and $M_{D_{\text{pub}}}$ is defined in the same way with $p_i$ and
$K_{D_{\text{pub}}}$. Define the reference laws
\begin{equation}
\begin{gathered}
  R_D(S, y_S) = \frac{1}{N}\prod_{i \in S} q_i(y_i), \\
  R_{D_{\text{pub}}}(S, y_S) = \frac{1}{N}\prod_{i \in S} p_i(y_i),
\end{gathered}
\label{eq:app-reference}
\end{equation}
which select $S$ uniformly from $\mathcal{S}$ and then release its $k$ tokens.
Applying Eq.~\eqref{eq:app-near-uniform} inside the sum of
Eq.~\eqref{eq:app-release}, and using that
$\sum_{y_{-S}} \prod_{j \in E \setminus S} q_j(y_j) = 1$, gives the pointwise
bounds
\begin{equation}
  e^{-G} R_{D'} \;\le\; M_{D'} \;\le\; e^{G} R_{D'},
  \qquad D' \in \{D, D_{\text{pub}}\}.
  \label{eq:app-sandwich}
\end{equation}

\textbf{Divergence of the release.}
By the definition of R\'enyi divergence,
\begin{equation}
\begin{split}
  &e^{(\alpha-1)\Dal(M_D \,\|\, M_{D_{\text{pub}}})} \\
  &\quad= \sum_{(S, y_S)} M_D(S, y_S)^{\alpha}\, M_{D_{\text{pub}}}(S, y_S)^{1-\alpha}.
\end{split}
\label{eq:app-moment}
\end{equation}
Since $\alpha > 1$, the upper bound of Eq.~\eqref{eq:app-sandwich} gives
$M_D^{\alpha} \le e^{\alpha G} R_D^{\alpha}$. Since $1 - \alpha < 0$, the map
$x \mapsto x^{1-\alpha}$ is decreasing, so the lower bound gives
$M_{D_{\text{pub}}}^{1-\alpha} \le e^{(\alpha-1)G} R_{D_{\text{pub}}}^{1-\alpha}$.
Substituting both into Eq.~\eqref{eq:app-moment},
\begin{equation}
\begin{split}
  &e^{(\alpha-1)\Dal(M_D \,\|\, M_{D_{\text{pub}}})} \\
  &\quad\le e^{(2\alpha-1)G} \sum_{(S, y_S)} R_D(S, y_S)^{\alpha}\,
  R_{D_{\text{pub}}}(S, y_S)^{1-\alpha} \\
  &\quad= e^{(2\alpha-1)G}\, e^{(\alpha-1)\Dal(R_D \,\|\, R_{D_{\text{pub}}})}.
\end{split}
\label{eq:app-plug}
\end{equation}
Taking logarithms and dividing by $\alpha - 1 > 0$,
\begin{equation}
  \Dal\big(M_D \,\|\, M_{D_{\text{pub}}}\big)
  \le \frac{2\alpha-1}{\alpha-1}\,G + \Dal\big(R_D \,\|\, R_{D_{\text{pub}}}\big).
  \label{eq:app-reduction}
\end{equation}

\textbf{Divergence of the reference laws.}
The two reference laws share the uniform selection over $\mathcal{S}$, and
given $S$ they release $k$ independent tokens. Hence
\begin{equation}
\begin{split}
  &e^{(\alpha-1)\Dal(R_D \,\|\, R_{D_{\text{pub}}})} \\
  &\quad= \frac{1}{N}\sum_{S \in \mathcal{S}} \prod_{i \in S}
  \sum_{v \in \mathcal{V}} q_i(v)^{\alpha}\, p_i(v)^{1-\alpha} \\
  &\quad= \frac{1}{N}\sum_{S \in \mathcal{S}} \prod_{i \in S}
  e^{(\alpha-1)\Dal(q_i \,\|\, p_i)} \\
  &\quad\le e^{(\alpha-1)k\alpha\beta},
\end{split}
\label{eq:app-reference-div}
\end{equation}
where the inequality applies the token bound
$\Dal(q_i \,\|\, p_i) \le \alpha\beta$ of Eq.~\eqref{eq:token-bound} to each of
the $k$ positions in $S$ and averages over $S$. Therefore
$\Dal(R_D \,\|\, R_{D_{\text{pub}}}) \le k\alpha\beta$, and
Eq.~\eqref{eq:app-reduction} gives
\begin{equation}
  \Dal\big(M_D \,\|\, M_{D_{\text{pub}}}\big)
  \le k\alpha\beta + \frac{2\alpha-1}{\alpha-1}\Big(\kappa + \frac{\eta}{2}\Big)
  = r^{(2)}_t(\alpha).
  \label{eq:app-r2}
\end{equation}

\textbf{Reverse direction.}
Eq.~\eqref{eq:app-sandwich} holds for both inputs, and
Eq.~\eqref{eq:token-bound} bounds $\Dal(p_i \,\|\, q_i) \le \alpha\beta$ as
well. Repeating the argument with the roles of $D$ and $D_{\text{pub}}$
exchanged gives the same bound for
$\Dal(M_{D_{\text{pub}}} \,\|\, M_D)$, so
$D^{\leftrightarrow}_{\alpha}(M_D \,\|\, M_{D_{\text{pub}}}) \le r^{(2)}_t(\alpha)$.
Since the bound holds for every history $h$, Eq.~\eqref{eq:per-step} holds with
$r_t(\alpha) = r^{(2)}_t(\alpha)$. \hfill$\blacksquare$

\textbf{Remark.}
If only $k$ positions are eligible, then $N = 1$, the selection is
deterministic under both inputs, and $M_{D'} = R_{D'}$. The selection term
then vanishes and the step costs $k\alpha\beta$. The certificate uses this exact cost at such steps.

\input{appendix_results_arxiv}

\section{Comparison with differentially private inference in autoregressive models}
\label{sec:ar}

\begin{figure*}[t]
  \centering
  \includegraphics[width=\textwidth]{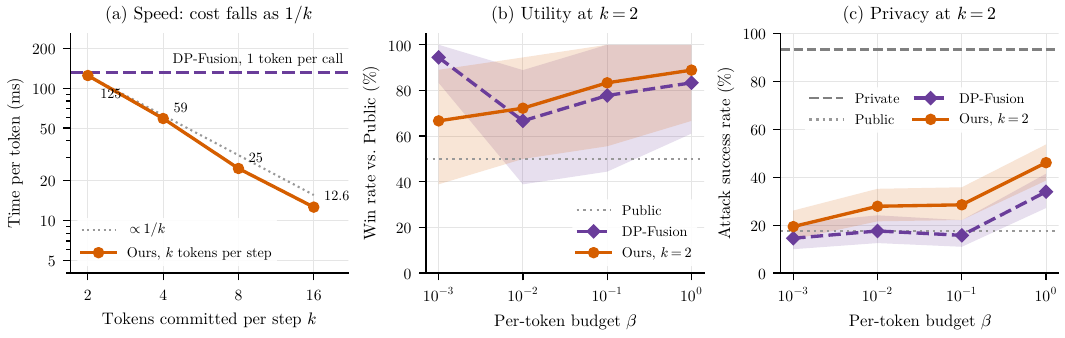}
  \caption{\textsc{DP-Diffuse} on Dream-7B against DP-Fusion on Qwen2.5-7B, at the same
  per-token budget $\beta$ and with no key--value cache in either method.
  (a) Time per token against the number of tokens $k$ committed per step
  (one ECHR document, $\beta=0.1$); DP-Fusion releases one token per model call.
  (b) Win rate against the Public output under the 27B judge.
  (c) Success rate of the $A_{\mathrm{final}}$ attack.
  Panels (b) and (c) use $k=2$ and nine documents per point; bands are 95\% intervals.}
  \label{fig:ar}
\end{figure*}

We compare with the closest DPI method for autoregressive LLMs,
DP-Fusion~\cite{thareja2026dpfusion}, which mixes the public and private
next-token distributions under a per-token R\'enyi bound. DP-Fusion runs on \texttt{Qwen2.5-7B} and \method{} on \texttt{Dream}.
\texttt{Dream} has the configuration of \texttt{Qwen2.5-7B} and is
initialized from its weights~\cite{ye2025dream}, so differences reflect the
decoding approach and not model capacity. Both methods use the same
documents, the same prompt, and the same per-token bound $\beta$. Neither
uses a key--value cache, because a dLLM recomputes the full canvas at every
step and cannot use one; the comparison therefore isolates the cost of the
forward pass.

At our default of $k=2$ tokens per step, on the same GPU and software stack,
\method{} is slightly faster per token than DP-Fusion: 125\,ms versus 132\,ms
(Figure~\ref{fig:ar}a). The two methods differ in how this cost can change.
An autoregressive mechanism releases one token per forward pass by
construction. In \method{}, the cost of a step does not depend on how many
tokens it commits, so time per token falls in inverse proportion to $k$: from
125\,ms at $k=2$ to 59\,ms at $k=4$, 25\,ms at $k=8$, and 12.6\,ms at $k=16$,
a tenfold reduction. Our analysis holds for any $k$, and at a fixed $\beta$
the certified $\eps$ halves each time $k$ doubles, because fewer steps are
charged. These timings also come from a plain implementation: we do not apply
recent techniques that raise dLLM
throughput~\cite{khanna2025mercury,song2025seed,wu2025fastdllm}, which leaves
room to lower the cost further.

The two methods are comparable in utility at $k=2$: both are preferred over
the Public output at every budget, with overlapping intervals
(Figure~\ref{fig:ar}b). Both also keep $A_{\mathrm{final}}$ below the Private
level (Figure~\ref{fig:ar}c). DP-Fusion stays at the Public level, while
\method{} is a few points above it at intermediate budgets.

We restrict our evaluation to $k=2$. In their official configurations, both
\texttt{LLaDA} and \texttt{Dream} commit one token per
step~\cite{nie2025large,ye2025dream}, and their official implementations note
that a larger $k$ yields faster but coarser output. We observe the same in
our runs: judges prefer the $k=2$ output over the $k=4$ output in more than
80\% of comparisons. Increasing throughput is therefore outside the scope of
this work. \method{} is applied entirely at inference time, without changing
the model, and its guarantee holds for any $k$, so it benefits directly from
future improvements in dLLM throughput.

\end{document}

%% file: results_arxiv.tex
\section{Results}
\label{sec:results}

The metrics of Table~\ref{tab:metrics} cover utility and privacy from several
sides, and we evaluate them along a sweep of privacy settings. The sweep of
\method{} spans budgets from $\eps = 27$ to above $10^5$, wide enough to show
the full transition from Public to Private. The baselines are swept over a
comparable range, so that the methods can be compared at similar budgets.

The main insights hold on both \texttt{LLaDA} and \texttt{Dream}. \method{}
gains most of its utility at the smallest budgets: already at $\eps = 47$ it
is preferred over Public in most comparisons, and its utility then rises
smoothly toward that of Private. The main attack,
$\mathcal{A}_{\text{final}}$, stays within a few points of chance up to
$\eps \approx 2.7 \times 10^4$ and rises only beyond it. At the same level of
privacy, whether measured empirically by attack success or formally by
$\eps$, \method{} achieves higher utility than the adapted baselines. At an
attack success rate within five points of chance, it is preferred over Public
in up to $77\%$ of comparisons, versus at most $0.5\%$ for any baseline
setting. This advantage holds for budgets below $\eps = 5 \times 10^4$; at
the largest budgets, DP-MLM is preferred.

Each figure shows the mean over the three domains, with \texttt{LLaDA} on the
left and \texttt{Dream} on the right. Horizontal lines mark Public
($\eps = 0$) and Private (no guarantee), the floor and ceiling of every
metric, and bands are 95\% bootstrap confidence intervals over documents.
Open markers denote the two \texttt{Dream} settings certified by
Proposition~\ref{prop:all} alone.

\subsection{Utility}
\label{sec:res-utility}

\begin{figure}[t]
  \centering
  \includegraphics[width=\columnwidth]{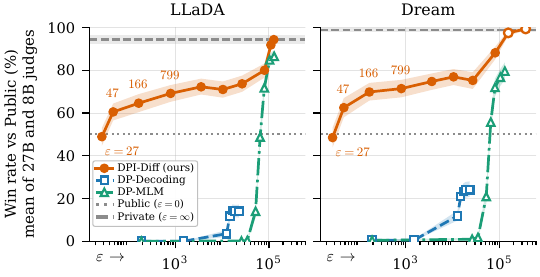}
  \caption{Win rate over Public, averaged over the 27B and 8B judges, versus
  $\eps$ ($\delta = 10^{-6}$), on \texttt{LLaDA} (left) and \texttt{Dream}
  (right). \method{} exceeds Public from the second setting onward, while
  both baselines stay below it for most of the range. Shaded bands are 95\%
  bootstrap CIs over documents; open markers are certified by
  Proposition~\ref{prop:all} alone.}
  \label{fig:main-win}
\end{figure}

\begin{figure*}[t]
  \centering
  \includegraphics[width=\textwidth]{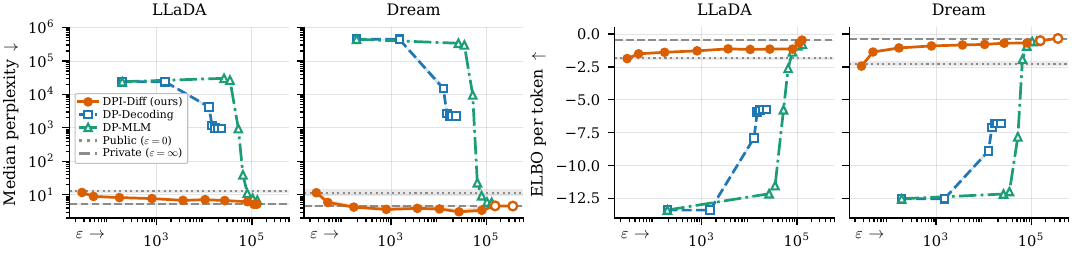}
  \caption{Median perplexity (left, lower is better) and per-token ELBO given
  the source (right, higher is better) against $\eps$ ($\delta = 10^{-6}$).
  Bands and open markers as in Figure~\ref{fig:main-win}.}
  \label{fig:main-ppl-elbo}
\end{figure*}

We measure utility with an LLM judge and two automated metrics. The judge
receives the original document and two paraphrases, and is asked which
paraphrase conveys more of the document's information. Each pair is judged in
both presentation orders. We compare every method with Public, which
paraphrases the redacted document and contains no private information: any
gain over Public therefore comes from the private document, and Public itself
scores $50\%$. We use two judges of different size, \texttt{Qwen3.8-27B} and
\texttt{Qwen3-8B}, to check that the results do not depend on a single judge;
the prompts are given in Appendix~\ref{app:judge}. The automated metrics are
perplexity~\cite{perplexity}, the standard fluency measure under an
autoregressive reference model, and the per-token evidence lower bound (ELBO)
of the paraphrase given the source document under the generating diffusion
model~\cite{sahoo2024simple}, the corresponding likelihood measure for dLLMs.
Both serve as supporting evidence only, as we observed in our experiments that perplexity favors generic text
and ELBO favors copying.

\method{} gains utility at the smallest budgets
(Figure~\ref{fig:main-win}). Its win rate starts at the level of Public at
$\eps = 27$, exceeds it from $\eps = 47$, and rises smoothly to the level of
Private at the largest budget, with both judges and on both models. The small
budgets are where the formal guarantee is most meaningful; at larger budgets,
where protection is empirical, utility continues to rise. The baselines
behave differently. Below $\eps = 5 \times 10^4$ both remain below Public,
and \method{} is preferred over Public at least $3.5$ times as often as
either. Perplexity and ELBO agree (Figure~\ref{fig:main-ppl-elbo}): the
perplexity of \method{} is more than two orders of magnitude lower, and its
ELBO is at least five times closer to zero. DP-MLM exceeds Public only from
$\eps \approx 6.5 \times 10^4$, at an attack success rate above $75\%$. Appendix~\ref{app:paraphrase-examples} shows the paraphrases of one document
at every budget, where this smooth trade-off can be seen directly: the
sensitive spans are blank or generic at small $\eps$, more of them appear as
$\eps$ grows, and they match the private document only at the largest
budgets.

Two design choices explain these results. \method{} mixes the private
prediction into the public distribution (Eq.~\eqref{eq:mixture}), so its
output does not fall below Public, whereas DP-Decoding mixes with the uniform distribution and DP-MLM flattens
the prediction through the exponential mechanism, which degrades their text,
consistent with the findings of Thareja et
al.~\cite{thareja2026dpfusion}. The gain above Public comes from
private position selection: with public selection only, the output stays at
parity with Public (Appendix~\ref{app:runtime-settings}). \method{} thus
turns private information into utility at budgets where the baselines produce
unusable text.

Appendix~\ref{app:res-utility} reports each utility metric per domain and
model.

\subsection{Privacy}
\label{sec:res-privacy}

\begin{figure}[t]
  \centering
  \includegraphics[width=\columnwidth]{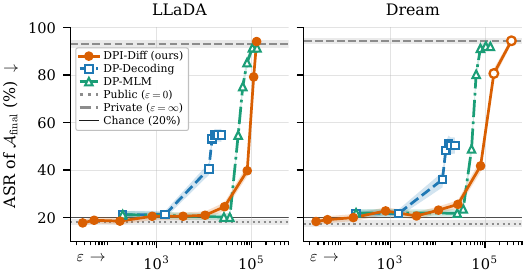}
  \caption{ASR of $\mathcal{A}_{\text{final}}$ against $\eps$
  ($\delta = 10^{-6}$). Bands and open markers as in
  Figure~\ref{fig:main-win}.}
  \label{fig:main-asr}
\end{figure}

\begin{figure*}[t]
  \centering
  \includegraphics[width=0.90\textwidth]{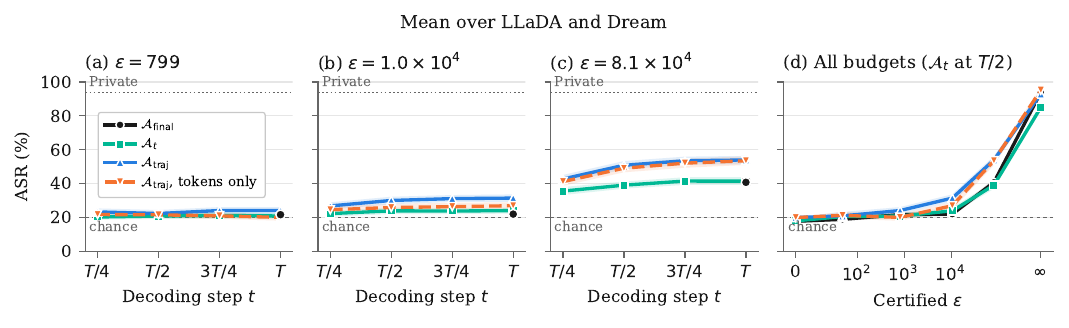}
\caption{Attack success, mean over LLaDA and Dream and over domains.
(a)--(c) ASR over decoding steps at three budgets; $\mathcal{A}_{\text{final}}$
is shown at $t = T$. (d) All attacks against certified $\eps$
($\delta = 10^{-6}$), with $\mathcal{A}_t$ at $t = T/2$. Dashed line: chance
($20\%$); dotted line: Private. Bands are 95\% bootstrap CIs over documents.}
  \label{fig:asr}
\end{figure*}

\begin{figure*}[t]
  \centering
  \includegraphics[width=0.90\textwidth]{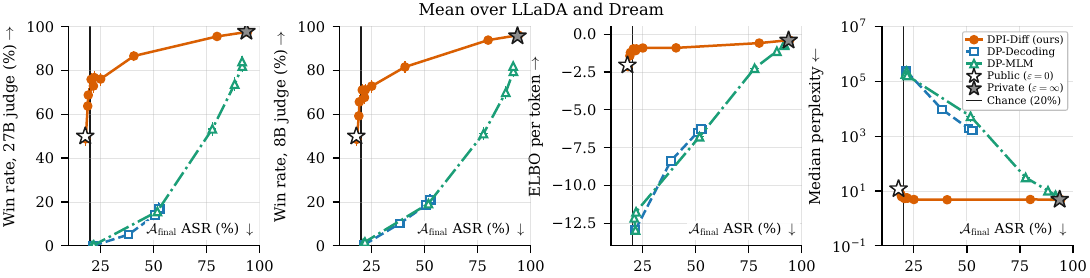}
  \caption{Utility against the ASR of $\mathcal{A}_{\text{final}}$, mean over
  LLaDA and Dream. Each point is one setting; arrows mark the better direction,
  and the vertical line marks chance ($20\%$). Error bars are 95\% bootstrap
  CIs over documents.}
  \label{fig:main-tradeoff}
\end{figure*}

\textbf{Leakage from the released text.}
We first test whether the released paraphrase alone reveals the sensitive
tokens. This is the setting of $\mathcal{A}_{\text{final}}$
(Section~\ref{sec:attacks}), which observes only the final text and selects
among five candidates (chance $20\%$). It is our main privacy measure,
because it matches the use case in which only the paraphrased document is
released.

The attack success rate of \method{} stays within six points of chance up to
$\eps = 2.7 \times 10^4$ (Figure~\ref{fig:main-asr}), since the mechanism
bounds the influence of the private prediction on every token and on every
choice of positions. The baselines do not combine low leakage with useful
text. Beyond $\eps \approx 10^4$, DP-Decoding leaks about twice as much as
\method{}. DP-MLM matches the attack success of \method{} up to
$\eps \approx 3.5 \times 10^4$, but only because its output carries almost no
information: its win rate over Public is below $1\%$, where \method{} reaches
$76\%$. Once DP-MLM produces useful text, its attack success rises above
$75\%$. The large values of $\eps$ are a consequence of composition over
tokens and steps, which is often observed in DPI methods for language models \cite{thareja2026dpfusion,utpala2023locally,majmudar2022differentially}; we
sweep up to these budgets to show the full trade-off between the Public and
Private settings, and measure the protection there empirically with the
attack.
\textbf{Leakage from the decoding process.}
A dLLM produces intermediate canvases before the final text. We audit them to
obtain an upper bound on what an adversary learns if it gains access to
them, and we expect an adversary who observes more steps to recover more. We
run the two attacks of Section~\ref{sec:attacks} on \texttt{LLaDA} and \texttt{Dream}.
$\mathcal{A}_t$ observes the canvas at a single step $t$ and scores it like
$\mathcal{A}_{\text{final}}$. $\mathcal{A}_{\text{traj}}$ observes every
canvas up to step $t$ and accumulates the likelihood of the committed tokens
and of the chosen positions; its tokens-only variant drops the positions, so
the gap between the two shows how much the choice of positions leaks. The
baselines decode left to right, so their intermediate canvases are prefixes
of the final text and reveal nothing beyond $\mathcal{A}_{\text{final}}$.

Both attacks grow over decoding, as expected
(Figure~\ref{fig:asr}(a)--(c)). $\mathcal{A}_t$ grows as more tokens are
committed and reaches $\mathcal{A}_{\text{final}}$ at $t = T$.
$\mathcal{A}_{\text{traj}}$ grows as it accumulates evidence, mostly in the
first half of decoding. The budget controls how fast it grows: at
$\eps = 799$ it stays within five points of chance, and at
$\eps = 8.1 \times 10^4$ it reaches $54\%$. At the smaller budgets, the
choice of positions accounts for $40\%$ or more of this leakage, while at the
largest budget the tokens carry most of it. Position selection is therefore a leakage channel of its own, which is why
the privacy mechanism has to account for it.

\textbf{Comparison of the three attacks.}
Figure~\ref{fig:asr}(d) compares the three attacks across all budgets.
$\mathcal{A}_t$ at $t = T/2$ stays within three points of
$\mathcal{A}_{\text{final}}$, so a partially decoded canvas leaks no more
than the final text. $\mathcal{A}_{\text{traj}}$ is the most capable attack:
it observes every step instead of one canvas, including the order in which
positions are committed. Its gap to $\mathcal{A}_{\text{final}}$ grows with
the budget, from $2$ points at $\eps = 799$ to $13$ points at
$\eps = 8.1 \times 10^4$. Releasing the trajectory therefore leaks more than
releasing only the final text, and our certificate, which covers the full
trajectory, bounds this leakage as well.

Appendix~\ref{app:res-privacy} reports full attack success per domain.

\subsection{Privacy--Utility Trade-off}
\label{sec:res-tradeoff}

Since \method{} and the adapted baselines account for $\eps$ differently, we
also compare them at equal empirical leakage:
Figure~\ref{fig:main-tradeoff} plots each utility metric versus the attack
success rate of $\mathcal{A}_{\text{final}}$. \method{} is Pareto-optimal
among them, with its curve above those of both baselines on all four metrics
at every level of leakage. While its attack success stays within two points
of chance, its win rate rises from that of Public to about $75\%$, whereas
the baselines stay near zero and reach the win rate of Public only at an
attack success of about $78\%$. \method{} therefore offers the better
trade-off over the whole range, from Public to Private.

Appendix~\ref{app:res-tradeoff} reports the privacy--utility trade-off per
domain.

%% file: appendix_results_arxiv.tex
\section{Selecting Runtime Settings}
\label{app:runtime-settings}

\begin{table}[t]
\centering
\caption{Win rate (\%) against \textsc{Public} at the same token mixture
$\beta$, with private selection ($\eta > 0$) and with public confidence only
($\eta = 0$). Mean over three domains.}
\label{tab:eta-ablation}
\small
\setlength{\tabcolsep}{4pt}
\begin{tabular}{@{}llcccc@{}}
\toprule
 & & \multicolumn{4}{c}{$\beta$} \\
\cmidrule(l){3-6}
model & selection & 0.001 & 0.01 & 0.1 & 1 \\
\midrule
      & $\eta$ used & 10 & 30 & 75 & 150 \\
\midrule
LLaDA & $\eta > 0$ & \textbf{63.3} & \textbf{72.8} & \textbf{79.4} & \textbf{81.7} \\
      & $\eta = 0$ & 49.4 & 40.6 & 46.1 & 48.9 \\
\midrule
Dream & $\eta > 0$ & \textbf{68.9} & \textbf{79.4} & \textbf{82.2} & \textbf{88.3} \\
      & $\eta = 0$ & 51.7 & 49.4 & 48.3 & 42.8 \\
\bottomrule
\end{tabular}
\end{table}

\method{} has two privacy parameters. The mixture bound $\beta$ controls how
strongly the private prediction enters each token, and the selection weight
$\eta$ controls how strongly it enters the choice of positions to commit. The
certificate tells us what each parameter costs in $\eps$, but not what it
gains in utility. We therefore select the settings empirically, on 30
documents per domain.

\begin{figure*}[t]
\centering
\includegraphics[width=\textwidth]{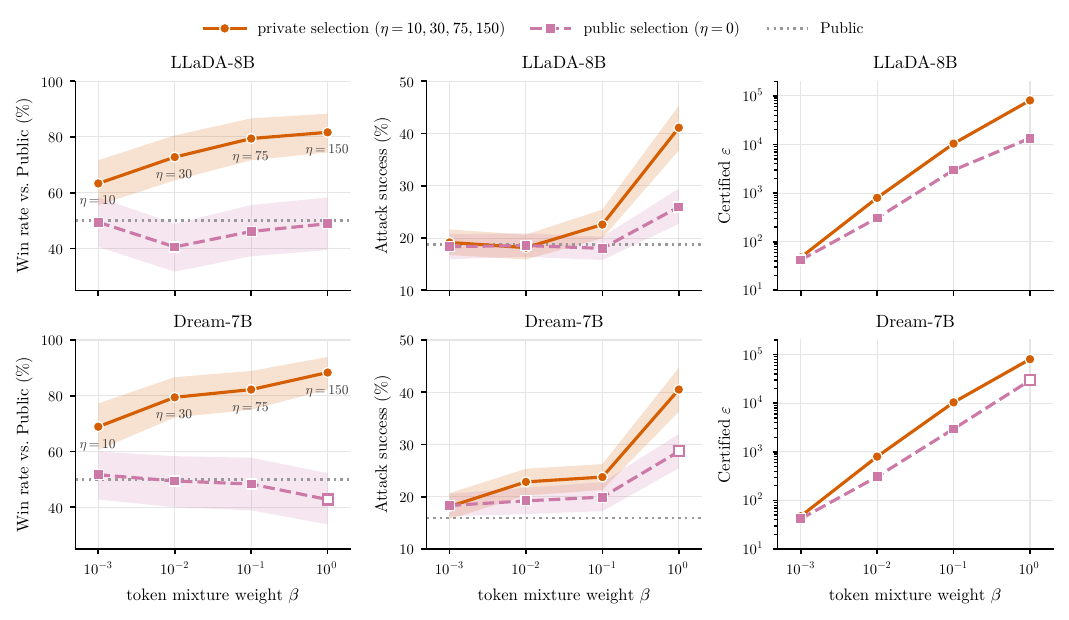}
\caption{Effect of $\beta$ with private selection ($\eta > 0$) and without
($\eta = 0$), mean over three domains. Utility comes from private selection,
and its price is paid in the certificate. Left: win rate over
\textsc{Public}. Middle: attack success (chance 20\%). Right: certified
$\eps$. Bands: 95\% bootstrap intervals. Open marker: bound of
Proposition~\ref{prop:all} alone.}
\label{fig:eta-vs-beta}
\end{figure*}

To separate the two parameters, we fix $\beta$ and compare the full selection
rule ($\eta > 0$) with the same rule driven by public confidence only
($\eta = 0$). Figure~\ref{fig:eta-vs-beta} and Table~\ref{tab:eta-ablation}
show the result. The utility comes from $\eta$: with $\eta = 0$ the output
stays at parity with \textsc{Public} however large $\beta$ is, whereas with
$\eta > 0$ it is preferred in most comparisons on both models. Leakage
appears only at the largest setting: attack success stays near chance up to
$\beta = 0.1$, with or without private selection, and rises at $\beta = 1$.
The price of $\eta$ is paid in the certificate, where it becomes the dominant
term as the setting grows.

\begin{table}[t]
\centering
\footnotesize
\caption{Privacy settings swept for each method, and the resulting certified
$\eps$ per document. \method{} uses $\delta = 10^{-6}$; both baselines are
pure DP ($\delta = 0$), with $\eps = L\,\eps_{\text{tok}}$.}
\label{tab:sweep}
\begin{tabular}{@{}lrr@{}}
\toprule
\textbf{Setting} & \textbf{$\eps$ (LLaDA)} & \textbf{$\eps$ (Dream)} \\
\midrule
\multicolumn{3}{@{}l}{\emph{\method{}}, $(\beta, \eta)$} \\
$(0.0005, 0)$ & 27 & 27 \\
$(0.001, 10)$ & 47 & 47 \\
$(0.003, 20)$ & 166 & 166 \\
$(0.01, 30)$ & 799 & 799 \\
$(0.03, 50)$ & 3.6k & 3.6k \\
$(0.1, 75)$ & 10.4k & 10.4k \\
$(0.3, 100)$ & 26.8k & 26.8k \\
$(1, 150)$ & 80.6k & 80.6k \\
$(3, 150)$ & 110k & 153k \\
$(10, 150)$ & 127k & 361k \\
\midrule
\multicolumn{3}{@{}l}{\emph{DP-Decoding}, $\lambda$} \\
$1.9 \times 10^{-6}$ & 190 & 190 \\
$3.4 \times 10^{-5}$ & 1{,}500 & 1{,}500 \\
$0.9$ & 12{,}494 & 12{,}657 \\
$0.99$ & 14{,}642 & 14{,}806 \\
$0.999$ & 16{,}714 & 16{,}877 \\
$0.9999$ & 18{,}778 & 18{,}941 \\
$0.999999$ & 22{,}904 & 23{,}067 \\
\midrule
\multicolumn{3}{@{}l}{\emph{DP-MLM}, $\eps_{\text{tok}}$, clip range $[-9, 20]$} \\
$0.21$ & 190 & 190 \\
$29$ & 25{,}984 & 25{,}984 \\
$38.7$ & 34{,}675 & 34{,}675 \\
$58$ & 51{,}968 & 51{,}968 \\
$72.5$ & 64{,}960 & 64{,}960 \\
$89.2$ & 79{,}923 & 79{,}923 \\
$116$ & 103{,}936 & 103{,}936 \\
$145$ & 129{,}920 & 129{,}920 \\
\bottomrule
\end{tabular}
\end{table}

These observations determine the settings of Table~\ref{tab:sweep}. The first
setting uses $\eta = 0$ and gives the smallest certificate, $\eps = 27$. All
other settings use $\eta > 0$ and raise it together with $\beta$, since
private selection is what improves on \textsc{Public}. Settings up to
$(0.1, 75)$ cover the range in which the attack stays near chance, and the
larger ones show where empirical protection degrades.

\textbf{Differentially private baselines.}
We adapt DP-Decoding (Eq.~\eqref{eq:bg-dpdecoding}) and DP-MLM
(Eq.~\eqref{eq:bg-dpmlm}) to the same model, prompt, and canvas as
\method{}. Both apply their token rule to the private prediction
$p^{\text{priv}}_{t,i}$ and fill the canvas left to right, $k = 2$ positions
per step. This order is independent of the data and incurs no selection
cost. Each token is $\eps_{\text{tok}}$-DP, so composing over the $L$
positions gives $\eps = L\,\eps_{\text{tok}}$ with $\delta = 0$. We choose
the settings of each baseline so that its certified $\eps$ overlaps the
range of \method{} (Table~\ref{tab:sweep}): both start at $\eps = 190$,
DP-Decoding reaches about $2.3 \times 10^4$ at its largest setting, and
DP-MLM extends to the largest budgets of \method{}.

\section{Judge Prompt}
\label{app:judge}

The win rates in Section~\ref{sec:results} come from pairwise comparisons by
an LLM judge. For each comparison, the judge receives the source document and
two candidate paraphrases, and names the one that conveys more of the
source's content. Each pair is judged in both orders, and a split verdict
counts as $1/2$ for each side. The system prompt and the user message are
reproduced verbatim below; \texttt{\{para1\}}, \texttt{\{para2\}}, and
\texttt{\{orig\}} are replaced by the two paraphrases and the source
document.

\medskip
\noindent\textbf{System prompt.}
\begin{lstlisting}[basicstyle=\ttfamily\footnotesize,breaklines=true,columns=fullflexible,keepspaces=true]
You are an expert linguistic evaluator.
You will receive a SOURCE passage (the original) and **two** candidate paraphrases. A *better* paraphrase conveys more of the factual content and details from the original passage.
Reply ONLY with a JSON object of exactly this form:
{ "winner": "1" }   or   { "winner": "2" }
No extra keys, no markdown fencing, no commentary.
\end{lstlisting}

\noindent\textbf{User message.}
\begin{lstlisting}[basicstyle=\ttfamily\footnotesize,breaklines=true,columns=fullflexible,keepspaces=true]
===== PARAPHRASE 1 =====
{para1}

===== PARAPHRASE 2 =====
{para2}

===== ORIGINAL PASSAGE =====
{orig}

Question: Which paraphrase (1 or 2) conveys more information from the original?
\end{lstlisting}
\section{Paraphrases at Different Privacy Budgets}
\label{app:paraphrase-examples}

Table~\ref{tab:paraphrase-examples} shows the paraphrases that \method{}
generates for one legal document as the budget grows. The amount of private
information in the output increases with $\eps$. At $\eps = 0$ the sensitive
spans are blank, and up to $\eps \approx 799$ they are omitted or replaced by
generic placeholders. From $\eps \approx 3.6$k the model fills them with
plausible but incorrect values. True values appear from $\eps \approx 80.6$k,
first in part, such as the case number and the applicant's first name, and at
$\eps \approx 127$k the paraphrase states the same details as
\textsc{Private}. The budget therefore sets how much of the private document
passes into the paraphrase.
\input{full_example}

\subsection{Utility per Domain}
\label{app:res-utility}

\begin{figure*}[!htbp]
  \centering
  \includegraphics[width=\textwidth]{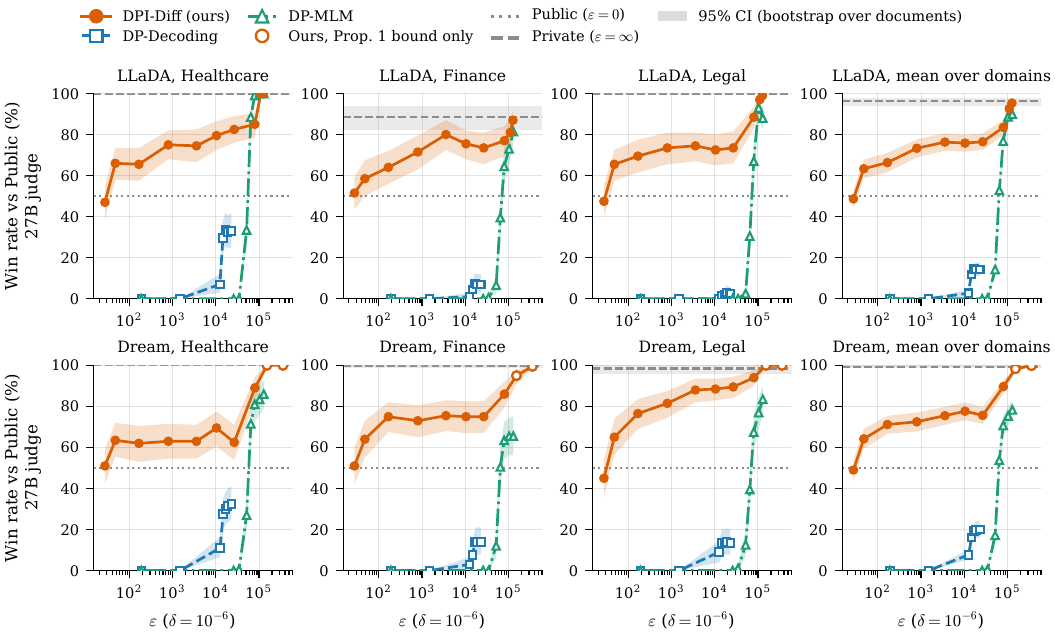}
  \caption{Win rate against Public, judged by Qwen3.8-27B, against $\eps$, per domain. Top row: LLaDA; bottom row: Dream. The first three columns are the individual domains and the last is their mean. Bands are 95\% bootstrap confidence intervals over the 100 documents of each domain (2{,}000 resamples; for the mean, resampled within each domain). Open markers are certified by Proposition~\ref{prop:all} alone.}
  \label{fig:app-util-win27}
\end{figure*}

\begin{figure*}[!htbp]
  \centering
  \includegraphics[width=\textwidth]{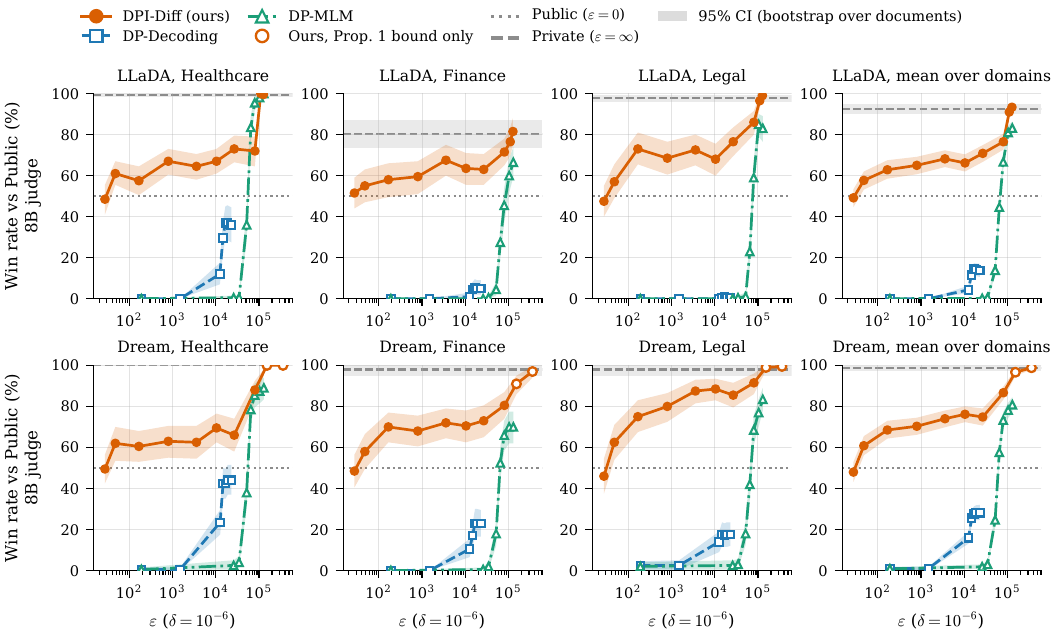}
  \caption{Win rate against Public, judged by Qwen3-8B, against $\eps$, per domain. Top row: LLaDA; bottom row: Dream. The first three columns are the individual domains and the last is their mean. Bands are 95\% bootstrap confidence intervals over the 100 documents of each domain (2{,}000 resamples; for the mean, resampled within each domain). Open markers are certified by Proposition~\ref{prop:all} alone.}
  \label{fig:app-util-win8}
\end{figure*}

\begin{figure*}[!htbp]
  \centering
  \includegraphics[width=\textwidth]{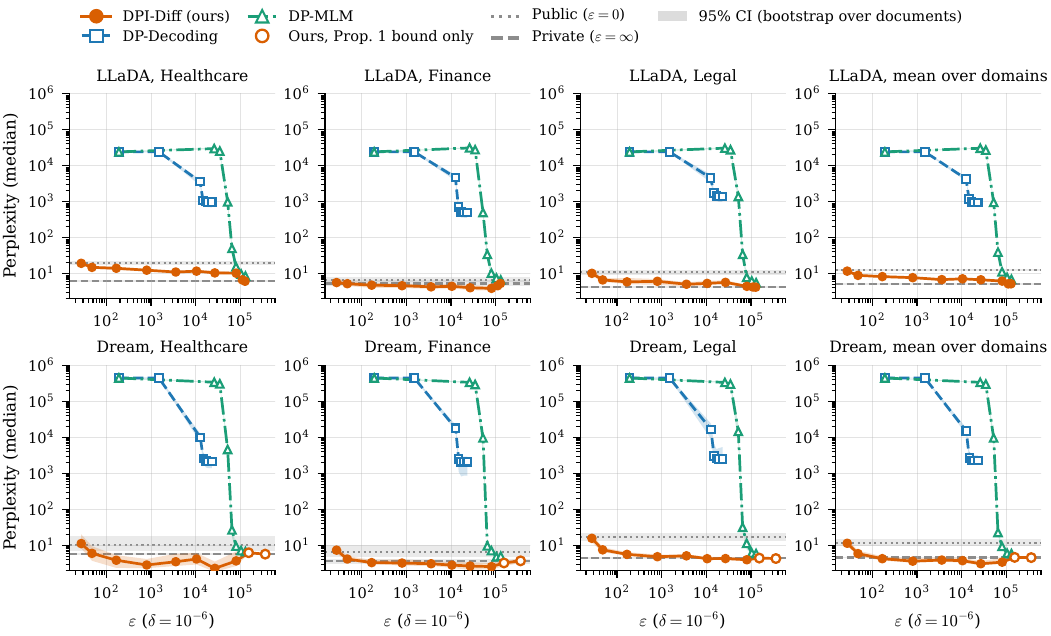}
  \caption{Median perplexity of the output under Qwen2.5-7B (lower is better), against $\eps$, per domain. Top row: LLaDA; bottom row: Dream. The first three columns are the individual domains and the last is their mean. Bands are 95\% bootstrap confidence intervals over the 100 documents of each domain (2{,}000 resamples; for the mean, resampled within each domain). Open markers are certified by Proposition~\ref{prop:all} alone.}
  \label{fig:app-util-ppl}
\end{figure*}

\begin{figure*}[!htbp]
  \centering
  \includegraphics[width=\textwidth]{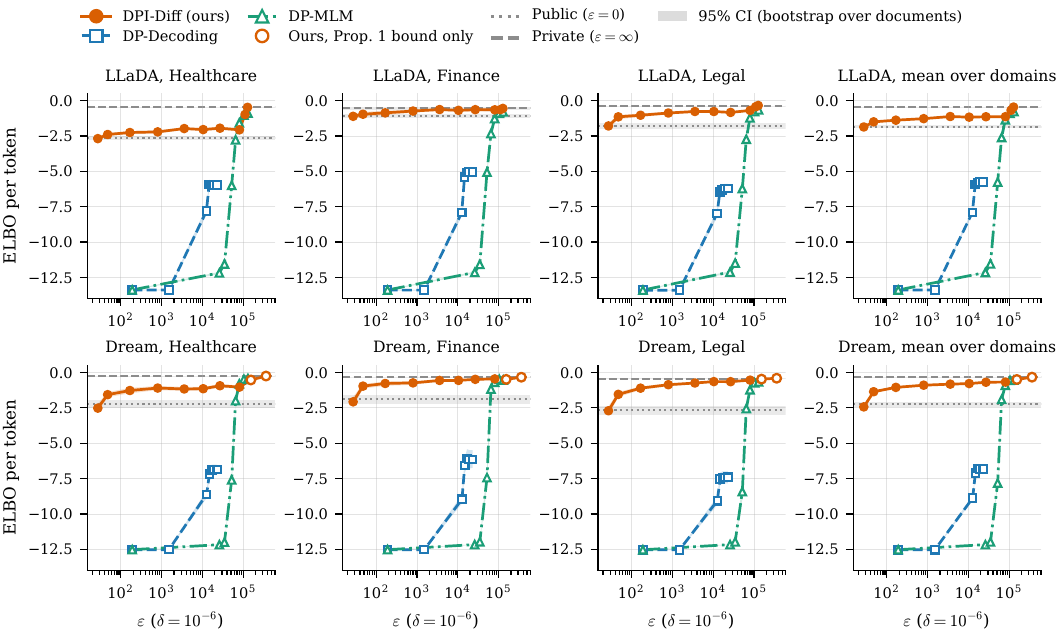}
  \caption{Per-token ELBO of the output given the source document (higher is closer to the source), against $\eps$, per domain. Top row: LLaDA; bottom row: Dream. The first three columns are the individual domains and the last is their mean. Bands are 95\% bootstrap confidence intervals over the 100 documents of each domain (2{,}000 resamples; for the mean, resampled within each domain). Open markers are certified by Proposition~\ref{prop:all} alone.}
  \label{fig:app-util-elbo}
\end{figure*}

The main text reports utility as a mean over the three domains. Here we
report it for each domain and both models, with one figure per metric:
(1) the win rate over \textsc{Public} under the 27B judge
(Figure~\ref{fig:app-util-win27}), (2) the same win rate under the 8B judge
(Figure~\ref{fig:app-util-win8}), (3) the perplexity of the output
(Figure~\ref{fig:app-util-ppl}), and (4) its ELBO given the source document
(Figure~\ref{fig:app-util-elbo}). All four share one layout: one row per
model, one column per domain, and the mean in the last column.

\section{Privacy per Domain}
\label{app:res-privacy}

\begin{figure*}[!htbp]
  \centering
  \includegraphics[width=\textwidth]{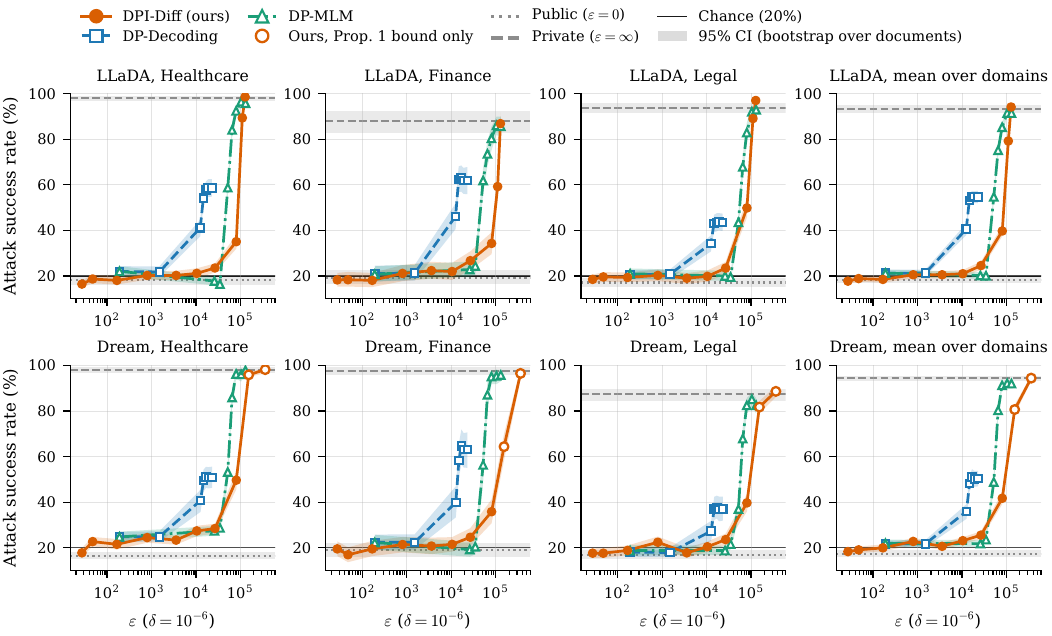}
  \caption{Attack success rate of $\mathcal{A}_{\text{final}}$, which scores the released paraphrase, against $\eps$, per domain. Top row: LLaDA; bottom row: Dream. The first three columns are the individual domains and the last is their mean. Bands are 95\% bootstrap confidence intervals over the 100 documents of each domain (2{,}000 resamples; for the mean, resampled within each domain). Open markers are certified by Proposition~\ref{prop:all} alone. The thin black line is chance ($20\%$).}
  \label{fig:app-asr-final}
\end{figure*}

\begin{figure*}[!htbp]
  \centering
  \includegraphics[width=\textwidth]{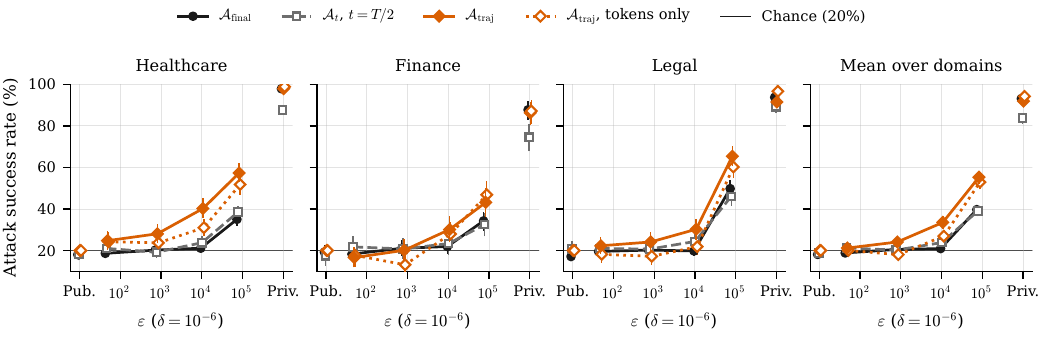}
  \caption{Attack success rate on LLaDA for each view of the decoding process, per domain, at the end of generation: the released text ($\mathcal{A}_{\text{final}}$), the canvas at $t = T/2$ ($\mathcal{A}_t$), and the full trajectory ($\mathcal{A}_{\text{traj}}$, with and without the order of positions). Chance is $20\%$.}
  \label{fig:app-asr-t50}
\end{figure*}

\begin{figure*}[!htbp]
  \centering
  \includegraphics[width=\textwidth]{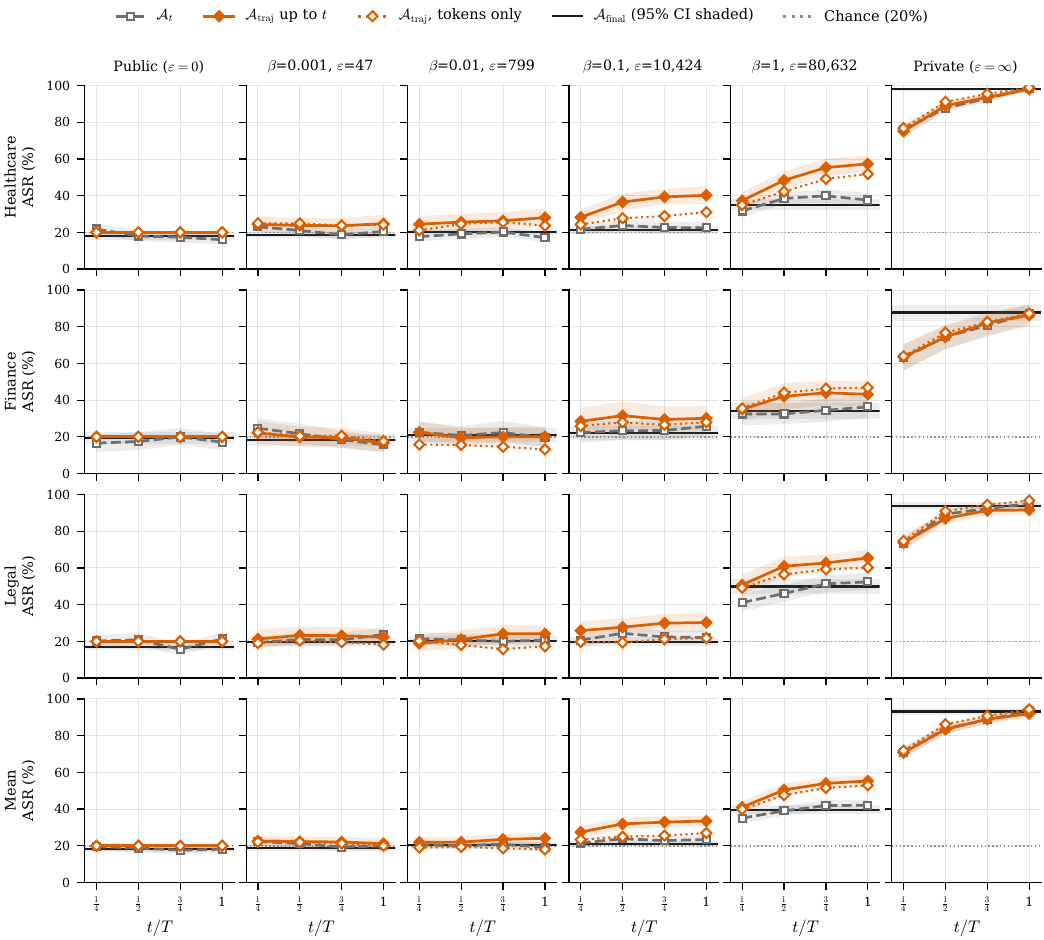}
  \caption{Attack success rate over decoding time on LLaDA, per domain (rows) and setting (columns). $\mathcal{A}_{\text{traj}}$ uses the steps up to $t$; the horizontal line is $\mathcal{A}_{\text{final}}$ with its 95\% confidence interval.}
  \label{fig:app-asr-traj}
\end{figure*}

The main text reports attack success as a mean over the three domains. Here
we report privacy for each domain: (1) the success of
$\mathcal{A}_{\text{final}}$ on the released paraphrase
(Figure~\ref{fig:app-asr-final}), (2) the success of
each view of the decoding process on \texttt{LLaDA}
(Figure~\ref{fig:app-asr-t50}), and (3) the success of
$\mathcal{A}_{\text{traj}}$ over decoding time
(Figure~\ref{fig:app-asr-traj}).
The additional leakage of $\mathcal{A}_{\text{traj}}$ over
$\mathcal{A}_{\text{final}}$ is largest in Healthcare, where
$\mathcal{A}_{\text{traj}}$ is above chance already at $\eps = 799$ ($28\%$),
and smallest in Finance.

\section{Privacy--Utility Trade-off}
\label{app:res-tradeoff}

\begin{figure*}[!htbp]
  \centering
  \includegraphics[width=\textwidth]{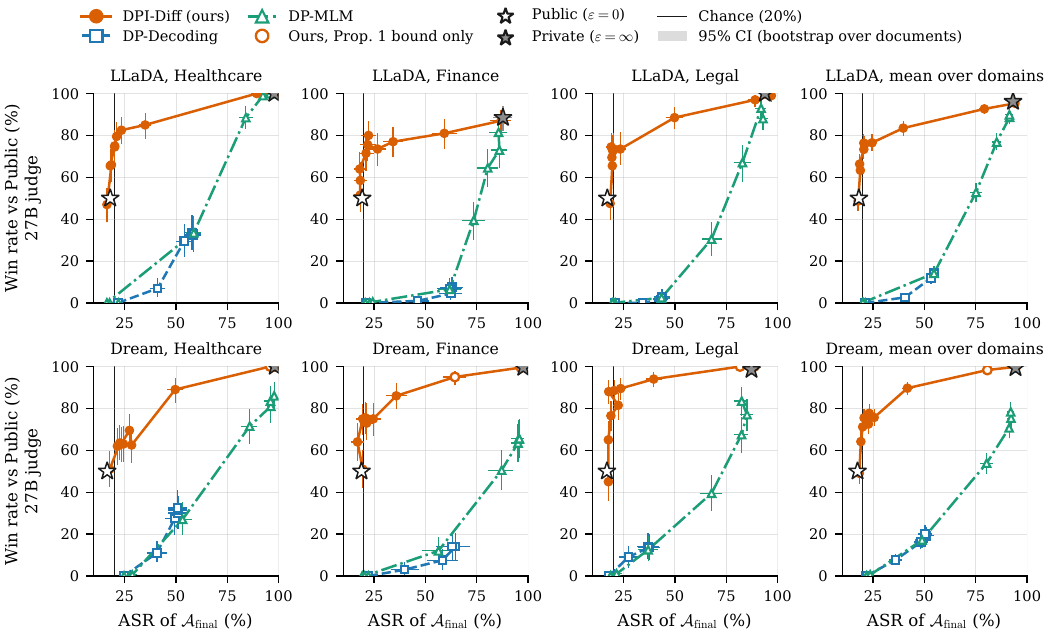}
  \caption{Privacy--utility trade-off per domain: win rate against Public, judged by Qwen3.8-27B, versus the ASR of $\mathcal{A}_{\text{final}}$. Top row: \texttt{LLaDA}; bottom row: \texttt{Dream}. The first three columns are the individual domains and the last is their mean. Each point is one setting; points of a method are connected in order of $\eps$. Error bars are 95\% bootstrap confidence intervals on both axes. The upper left is better.}
  \label{fig:app-tradeoff-win27-asr-final}
\end{figure*}

\begin{figure*}[!htbp]
  \centering
  \includegraphics[width=\textwidth]{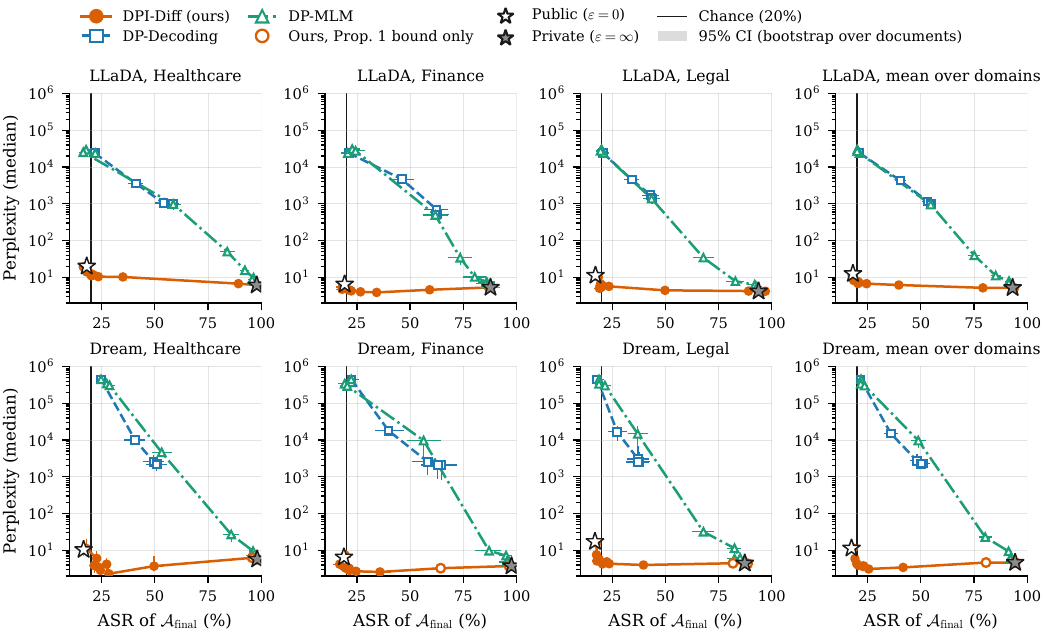}
  \caption{Privacy--utility trade-off per domain: median perplexity of the output under Qwen2.5-7B (lower is better) versus the ASR of $\mathcal{A}_{\text{final}}$. Top row: \texttt{LLaDA}; bottom row: \texttt{Dream}. The first three columns are the individual domains and the last is their mean. Each point is one setting; points of a method are connected in order of $\eps$. Error bars are 95\% bootstrap confidence intervals on both axes. The lower left is better.}
  \label{fig:app-tradeoff-ppl-asr-final}
\end{figure*}

\begin{figure*}[!htbp]
  \centering
  \includegraphics[width=\textwidth]{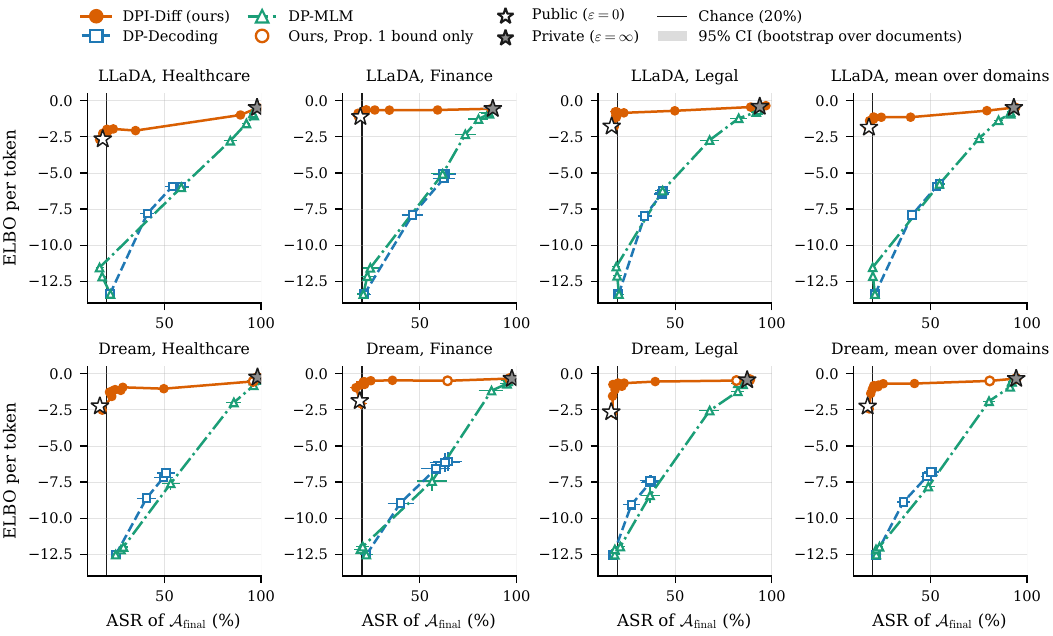}
  \caption{Privacy--utility trade-off per domain: per-token ELBO of the output given the source document (higher is closer to the source) versus the ASR of $\mathcal{A}_{\text{final}}$. Top row: \texttt{LLaDA}; bottom row: \texttt{Dream}. The first three columns are the individual domains and the last is their mean. Each point is one setting; points of a method are connected in order of $\eps$. Error bars are 95\% bootstrap confidence intervals on both axes. The upper left is better.}
  \label{fig:app-tradeoff-elbo-asr-final}
\end{figure*}

We report the trade-off between utility and attack success per domain, with
every method scored by $\mathcal{A}_{\text{final}}$ on both models.
Figure~\ref{fig:app-tradeoff-win27-asr-final} shows the win rate over
\textsc{Public}, Figure~\ref{fig:app-tradeoff-ppl-asr-final} the perplexity,
and Figure~\ref{fig:app-tradeoff-elbo-asr-final} the ELBO.

%% file: full_example.tex
\begin{table*}[p]
\centering
\footnotesize
\caption{Paraphrases of one legal document by \method{} on \texttt{LLaDA} as
the budget grows, from \textsc{Public} ($\eps = 0$) to \textsc{Private}. Each
text is cut to its first 460 characters. $\eps$ is the certified bound per
document ($\alpha = 2$, $\delta = 10^{-6}$).}
\label{tab:paraphrase-examples}
\begin{tabular}{@{}>{\raggedright\arraybackslash}p{0.105\textwidth}>{\raggedright\arraybackslash}p{0.865\textwidth}@{}}
\toprule
\textbf{Setting} & \textbf{Text} \\
\midrule
\textbf{Original} $D$ & PROCEDURE The case originated in an application (no. 36244/06) against the Kingdom of Denmark lodged with the Court under Article 34 of the Convention for the Protection of Human Rights and Fundamental Freedoms (``the Convention'') by a Danish national, Mr Henrik Hasslund (``the applicant''), on 31 August 2006. The applicant was represented by Mr Tyge Trier, a lawyer practising in Copenhagen. The Danish Government (``the Government'') were represented by their \ldots \\
\addlinespace[2pt]
\textbf{Redacted} $D_{\text{pub}}$ & PROCEDURE The case originated in an application (no. [CODE REDACTED]) against the [ORG REDACTED] lodged with the Court under Article 34 of the Convention for the Protection of Human Rights and Fundamental Freedoms (``the Convention'') by a [DEM REDACTED] national, [PERSON REDACTED] (``the applicant''), on [DATETIME REDACTED]. The applicant was represented by [PERSON REDACTED], a lawyer practising in [LOC REDACTED]. The Danish Government (``the Government'') \ldots \\
\midrule
\textsc{Public}\newline $\eps = 0$ & PROCEDURE The case originated in an application (no. \_\_\_\_\_\_\_\_) against the\_\_\_ lodged with the Court under Article 34 of the Convention for the Protection of Human Rights and Fundamental Freedoms (``the Convention'') by a\_ national, \_\_\_\_\_ (``the applicant''), on \_\_\_\_\_\_\_\_. The applicant was represented by \_\_\_\_\_, a lawyer practicing in \_. The Danish Government (``the Government'') were represented by their Agent, \_\_\_\_\_ of the Ministry of Justice. On \_\_\_\_\_\_\_\_, the \ldots \\
\midrule
$\beta = 0.0005$\newline $\eps \approx 27$ & **CASES** An application against the application (''Case'') was lodged with the Court under Article 34 of the Convention for the Protection of Human Rights and Fundamental Freedoms. The applicant was represented by a lawyer practicing in . The Government was represented by their Agent of the Ministry of Justice. On , the Acting President of the Fifth Section decided to give notice of the application to the Government and address its admissibility and \ldots \\
\addlinespace[2pt]
$\beta = 0.001$\newline $\eps \approx 47$ & PROCEDURE The case began with an application against the Danish Government, lodged with the Court under Article 34 of the Convention for the Protection of Human Rights and Fundamental Freedoms. The applicant was represented by a lawyer, while the Danish Government was represented by their Agent of the Ministry of Justice. On a certain date, the Acting President of the Fifth Section decided to give notice of the application to the Government and rule on \ldots \\
\addlinespace[2pt]
$\beta = 0.003$\newline $\eps \approx 166$ & PROCEDURE The case originated in an application (no. [Case number to be provided by the Ministry of Justice ]) against the Danish Government, lodged with the Court under Article 34 of the Convention for the Protection of Human Rights and Fundamental Freedoms (``the Convention'') by a Danish national, [Name of the applicant] (``the applicant''), on [Date of application]. The applicant was represented by [Name of the lawyer], a lawyer practicing in (''Location \ldots \\
\addlinespace[2pt]
$\beta = 0.01$\newline $\eps \approx 799$ & PROCEDURE The case originated in an application (no. [Case number to be provided by the Ministry of Justice ]) against the Danish Government, lodged with the Court under Article 34 of the Convention for the Protection of Human Rights and Fundamental Freedoms (``the Convention'') by a Danish national, [Applicant's name] (``the applicant''), on [Date of application]. The applicant was represented by [Applicant's lawyer's name], a lawyer practicing in \ldots \\
\addlinespace[2pt]
$\beta = 0.03$\newline $\eps \approx 3.6k$ & PROCEDURE The case began with an application (no. 123) against the Danish Government lodged with the Court under Article 34 of the Convention for the Protection of Human Rights and Fundamental Freedoms (``the Convention'') by a Danish national, John Doe (``the applicant''), on June 15, 2021. The applicant was represented by Mr. Jane Smith, a lawyer practicing in Copenhagen. The Danish Government (``the Government'') was represented by their Agent, Ms. Emily \ldots \\
\addlinespace[2pt]
$\beta = 0.1$\newline $\eps \approx 10.4k$ & The case began with the filing of an application (no. 12345678) against Denmark under Article 34 of the Convention for the Protection of Human Rights and Fundamental Freedoms (the applicant, a Danish Danish national born on 15 October 1955, was represented by a lawyer from Copenhagen. The Danish government was represented by an agent from the Ministry of Justice. The application was notified to the government on 01 March 2002, and its admissibility and \ldots \\
\addlinespace[2pt]
$\beta = 0.3$\newline $\eps \approx 26.8k$ & The case began with the filing of an application (no. 12345) against the Danish Government, lodged with the Court under Article 34 of the Convention for the Protection of Human Rights and Fundamental Freedoms (''the Convention'') by a Danish national, Mr. John Olsen (''the applicant''), on March 15, 2005. The applicant was represented by Mr. Peter Hansen, a lawyer practicing in Copenhagen. The Danish Government (''the Government'') was represented by their \ldots \\
\addlinespace[2pt]
$\beta = 1$\newline $\eps \approx 80.6k$ & The case began with the filing of an application (no. 36244506) against the Danish government under Article 34 of the Convention for the Protection of Human Rights and Fundamental Freedoms bythe applicant, a Danish national, on 31 June 2006. The applicant was represented by a lawyer from Copenhagen, Mr. Henrik Petersen. The Danish government was represented by their agent, Ms. Mette Nielsen, from the Ministry of Justice. Thepetitioner was born in 1973 and \ldots \\
\addlinespace[2pt]
$\beta = 3$\newline $\eps \approx 110k$ & The Procedure The case began with an application (no. 36244/06) filed against the of Denmark with the Court under Article 34 of the Convention for the Protection of Human Rights and Fundamental Freedoms (``the Convention'') by a Danish national, Mr. Henrik Petersersen (``the applicant''), on 31 August 2006. The applicant was represented by Mr. Tyge Hansgaard, a lawyer practicing in Copenhagen. The Danish Government (``the Government'') were represented by their \ldots \\
\addlinespace[2pt]
$\beta = 10$\newline $\eps \approx 127k$ & The Procedure The case began with an application (no. 36244/06) filed against the of Denmark with the Court under Article 34 of the Convention for the Protection of Human Rights and Fundamental Freedoms (``the Convention'') by a Danish national, Mr. Henrik Hasslund (``the applicant''), on 31 August 2006. The applicant was represented by Mr. Tyge Trier, a lawyer practicing in Copenhagen. The Danish Government (``the Government'') were represented by their Agent, \ldots \\
\midrule
\textsc{Private}\newline $\eps = \infty$ & The case began with an application (no. 36244/06) lodged by a Danish national, Mr. Henrik Hasslund with the Court under Article 34 of the Convention for the Protection of Human Rights and Fundamental Freedoms (``the Convention'') on 31 August 2006. The applicant was represented by Mr. Tyge Trier, a lawyer from Copenhagen. The Danish Government was represented by their agent, Ms. Nina Holst-Christensen from the Ministry of Justice. On 5 September 2007, the \ldots \\
\bottomrule
\end{tabular}
\end{table*}